\documentclass[prd,twocolumn,superscriptaddress]{revtex4-1}

\usepackage[T1]{fontenc}
\usepackage{amsmath,amssymb,bm}
\usepackage{graphicx}
\usepackage{dcolumn}
\usepackage{mathrsfs}
\usepackage[dvipsnames]{xcolor}
\usepackage[
  colorlinks=true,
  citecolor=Green,
  linkcolor=Green,
  urlcolor=Green
]{hyperref}

\begin{document}

\title{Pair-number Krylov complexity and its cosmological connection to dark matter relic abundance in modified gravity}
\author{Tao Li}
\email{2022700450@stu.jsu.edu.cn}
\author{Hai-Bing Fu}
\email{fuhb@gzmu.edu.cn}
\affiliation{Department of Physics, Guizhou Minzu University, Guiyang 550025, China}
\author{Lei-Hua Liu}
\email{liuleihua8899@hotmail.com}
\affiliation{Department of Physics, College of Physics, Mechanical and Electrical Engineering, Jishou University, Jishou 416000, China}

\begin{abstract}
We study a stable massive spectator scalar field during inflation, oscillatory preheating, and a subsequent radiation-like expansion in prescribed $f(R,\phi)$ and vacuum $F(R)$ benchmark histories. We independently evolve the Bogoliubov coefficients and a two-mode Schr\"odinger state to obtain the mode occupation $n^{(B)}_{\mathsf M,k}=|\beta_{\mathsf M,k}|^2$ and the pair-number Krylov complexity $C_{\mathsf M,k}=\sinh^2r^{(S)}_{\mathsf M,k}$. Both quantities grow near the inflationary exit, undergo phase-dependent oscillations during preheating, and approach late-time plateaus. Their independently calculated integrals over $1.25\leq\kappa\leq12$ agree numerically in both backgrounds. For the same vacuum Gaussian state and oscillator basis, the relation $C_{\mathsf M,k}=n^{(B)}_{\mathsf M,k}$ accounts for this agreement. The stable out spectrum and a specified radiation entropy history determine the finite-band contribution to the relic abundance of stable $\chi$ particles. Comparing this contribution with the observed cold-dark-matter density gives a lower bound on the late comoving radiation entropy for each prescribed production history. Therefore, the integrated pair-number Krylov complexity over the selected momentum band determines the corresponding comoving particle-number contribution. Dividing this contribution by the comoving radiation entropy gives the $\chi$-particle yield, which in turn determines the corresponding contribution to the dark-matter relic abundance through the particle mass. Thus, the finite-band Krylov complexity provides a quantitative measure of the dark-matter relic-abundance contribution generated by gravitational particle production, with the conversion fixed by the specified radiation entropy history.
\end{abstract}

\maketitle

\section{Introduction}
\label{sec-intro}

Primordial scalar and tensor measurements constrain the dynamics of inflation \cite{Planck:2018jri,BICEP:2021xfz}. Curvature corrections can support inflation and change the background near its end \cite{Clifton:2011jh,Nojiri:2017ncd,Starobinsky:1980te,Mukhanov:1981xt,Sotiriou:2008rp,DeFelice:2010aj,Elizalde:2010ts,Odintsov:2015gba}. The metric \(F(R)\) theory contains a scalaron. An \(f(R,\phi)\) theory can also contain a dynamical scalar. Their distinct background motions change the scale factor and its second conformal-time derivative. A spectator scalar therefore experiences different effective-frequency histories. Scalar-curvature inflation and its perturbations provide the setting for this comparison \cite{Kaiser:2010ps,Gong:2011uw,Langlois:2008mn,Noh:2001ia,Hwang:2002fp,Gong:2011qe}. Work on Higgs and curvature-driven inflation supplies further examples of these background degrees of freedom \cite{Whitt:1984pd,Makino:1991sg,Bezrukov:2007ep,Sebastiani:2013eqa}. Studies of the transition and subsequent oscillations show why the exit history matters for particle production \cite{vandeBruck:2016leo,Lopez:2021agu}.

A time-dependent gravitational background mixes positive- and negative-frequency modes \cite{Parker:1968mv,Parker:1969au,Birrell:1982ix,Fulling:1972md,Bunch:1978yq}. The canonical perturbation framework supplies the mode variables \cite{Sasaki:1986hm,Mukhanov:1988jd,Mukhanov:1990me}. The Bogoliubov amplitude \(\beta_{\mathsf M,k}\) determines the occupation of a selected mode in its chosen adiabatic basis. Particle excitation can start during inflation if the effective frequency varies sufficiently rapidly \cite{Garcia:2022vwm,Yu:2023ity}. Oscillations around the exit can then change the spectrum through successive nonadiabatic events \cite{Fedderke:2014ura,Basso:2022tpd,Kolb:2023ydq}. The final particle interpretation uses a stable adiabatic out region. The choice of the late particle basis matters when curvature oscillations persist \cite{Cembranos:2023urh,Feiteira:2025rpe}. Scalaron reheating and curvature-scalar preheating provide concrete motivation for the two backgrounds studied here \cite{Dorsch:2024nan,Dorsch:2026ref,Pineda:2024olh}. Related calculations also examine spectator production and heating in curvature-coupled models \cite{Watanabe:2015eia,Chowdhury:2025mye,Babichev:2020yeo,Opferkuch:2019zbd}. In this work the two gravitational actions motivate the comparison, but the numerical scale factors are prescribed benchmark histories. This distinction is important: the particle-production results depend on the specified expansion profiles and are not obtained by solving the full post-inflationary field equations of either theory.

A mode occupation is one value of a momentum spectrum. The full stable out spectrum determines the comoving number after momentum integration \cite{Chung:1998zb,Ema:2018ucl,Kolb:2020fwh,Kolb:2023ydq}. For a stable spectator, its yield is the comoving number divided by the comoving entropy of a thermal radiation bath. This yield determines a relic-density parameter \cite{Markkanen:2015xuw,Ling:2021zlj}. Relic calculations connect produced spectra to cosmological abundance, isocurvature, and structure-formation constraints \cite{Chung:2011xd,Garcia:2023awt,Wang:2024lva}. The measured cold-dark-matter density constrains the allowed contribution of a stable species that forms part of the dark matter \cite{Planck:2018vyg}. Entropy production during reheating changes this comparison \cite{Clery:2021bwz,Barman:2023opy,Henrich:2024rux,Lebedev:2022ljz,Clery:2023nrl,Cado:2024von}. A finite-band occupation integral gives a nonnegative contribution to the full comoving spectator number. For a stable species, its late value and a specified radiation entropy determine the corresponding yield and relic-abundance contribution. Comparing this contribution with the measured dark-matter density gives a lower bound on the comoving radiation entropy for each prescribed production history. The full out momentum spectrum gives the total relic abundance.

Krylov complexity measures the spreading of a state along a specified Krylov chain \cite{Parker:2018yvk,Dymarsky:2019elm,Caputa:2021sib,Patramanis:2021lkx}. Cosmological applications have studied squeezing, modified dispersion, thermal states, and post-inflationary evolution \cite{Li:2023ekd,Li:2024kfm,Li:2024iji,Li:2024ljz,Zhai:2024odw,Zhai:2024tkz,Liu:2025caj}. Other quantum settings show how the definition of the state and the chain affects the Krylov complexity \cite{Rabinovici:2020ryf,Jian:2020qpp,Dymarsky:2021bjq,Muck:2022xfc,He:2022ryk,Avdoshkin:2022xuw,Adhikari:2022whf,Erdmenger:2023wjg,Hashimoto:2023swv,Vasli:2023syq,Aguilar-Gutierrez:2023nyk,Huh:2023jxt,He:2024xjp,He:2024hkw}. Cosmological studies find phase-sensitive growth and oscillations in related squeezed-state constructions \cite{Li:2026jxx,Li:2026cry,Ma:2026ksc}. Here the Krylov sites count correlated \(\mathbf k,-\mathbf k\) pairs of the same spectator scalar used in the Bogoliubov calculation. The relation between particle production and Krylov complexity provides a natural route to connecting quantum-state evolution with cosmological relic abundance. For a two-mode squeezed state generated from the vacuum, the pair-number Krylov complexity is determined by the mean occupation of correlated modes with momenta $\mathbf{k}$ and $-\mathbf{k}$. This correspondence allows the momentum-resolved complexity spectrum to be related to the Bogoliubov particle spectrum. After integration over a selected momentum band, the resulting complexity determines the corresponding comoving particle-number contribution. For a stable spectator field, this contribution can be converted into a particle yield by specifying the comoving radiation entropy, and subsequently into a contribution to the dark-matter relic abundance through the spectator mass. Comparing this contribution with the observed cold-dark-matter density provides a cosmological constraint on the radiation entropy history. This connection gives pair-number Krylov complexity a direct cosmological interpretation in terms of the relic abundance generated by gravitational particle production.

Our aim is to establish a connection between pair-number Krylov complexity and the dark-matter relic abundance through gravitational particle production. We independently evolve the Bogoliubov coefficients and the two-mode squeezed state from the same spectator-field action, and compare their mode-resolved evolution and finite-band momentum integrals. For the same vacuum Gaussian state, oscillator basis, and phase convention, the occupation-complexity identity establishes the correspondence between the two descriptions. We then use the resulting adiabatic out spectrum together with a specified radiation entropy history to calculate the finite-band contribution to the dark-matter relic abundance of stable $\chi$ particles. The integrated pair-number Krylov complexity determines the corresponding comoving particle-number contribution, which is converted into a particle yield through the comoving radiation entropy and then into a relic-abundance contribution through the particle mass. Comparing this contribution with the observed dark-matter density provides a cosmological constraint on the radiation entropy history. Throughout the plots, we use the e-folding number ${\cal N}_{\mathsf M}=\ln\left(\frac{a_{\mathsf M}}{a_{\mathsf M,\mathrm{end}}}\right)$, with the inflationary exit at ${\cal N}_{\mathsf M}=0$. Each prescribed background maps the conformal-time boundaries to its own e-folding values. The oscillatory interval represents the preheating benchmark, while the final interval describes the subsequent radiation-like expansion history.

The remainder of this paper is organized as follows. In Sec.~\ref{sec-particle}, we present the theoretical framework, introduce the prescribed gravitational backgrounds, and investigate gravitational particle production across the inflationary exit, preheating, and radiation-like expansion stages. In Sec.~\ref{sec-complexity}, we develop the two-mode squeezed-state description of pair-number Krylov complexity, compare the independent Bogoliubov and Schrödinger calculations, and establish the connection between the finite-band complexity and the dark-matter relic-abundance contribution. This section also discusses the out-mode pair-counting statistics associated with the same complexity. Finally, Sec.~\ref{sec-conclusion} summarizes our main results and conclusions.

\section{Bogoliubov particle production in prescribed modified-gravity backgrounds}
\label{sec-particle}

We work in the Jordan frame and adopt a spatially flat FLRW geometry
\begin{equation}
\begin{split}
    ds_{\mathsf M}^{2}=a_{\mathsf M}^{2}(\eta)\left(-d\eta^{2}+\delta_{ij}dx^{i}dx^{j}\right),
\label{eq-flrw}
\end{split}
\end{equation}
where $a_{\mathsf M}$ is the Jordan-frame scale factor and $\delta_{ij}$ is the spatial Euclidean metric. Here \(\mathsf{M}\in\{\mathrm{FRP},\mathrm{FR}\}\). The label \(\mathrm{FRP}\) denotes the curvature-scalar model studied in the main analysis. The label \(\mathrm{FR}\) denotes the vacuum-curvature reference. No summation over \(\mathsf M\) is implied. A prime denotes differentiation with respect to the conformal time \(\eta\). Unless an Einstein-frame label is displayed, \(a_{\mathsf M}\), \(H_{\mathsf M}\), and \(\epsilon_{\mathsf M}=-\dot H_{\mathsf M}/H_{\mathsf M}^{2}\) are Jordan-frame quantities.

\begin{table*}[t]
\centering
\caption{Curvature-scalar model and vacuum-curvature reference used in the stage-resolved analysis.}
\label{tab-actions}
\begin{ruledtabular}
\begin{tabular}{clll}
\(\mathsf M\) & model & action & background degree of freedom \\
\hline
\(\mathrm{FR}\) & vacuum \(F(R)\) & action~\eqref{eq-FR-action} & scalaron \\
\(\mathrm{FRP}\) & curvature-scalar \(f(R,\phi)\) & action~\eqref{eq-FRP-action} & scalaron and scalar \\
\end{tabular}
\end{ruledtabular}
\end{table*}

\subsection{Common spectator action and canonical Hamiltonian}

The same real spectator field \(\chi\) is placed on the main and reference backgrounds. Its covariant action is
\begin{equation}
 S_{\chi,\mathsf{M}}=-\frac12\int d^4x\sqrt{-g_{\mathsf{M}}}
 \left[g_{\mathsf{M}}^{\mu\nu}\partial_\mu\chi\partial_\nu\chi
 +(m_\chi^2+\xi_\chi R_{\mathsf{M}})\chi^2\right],
 \label{eq-spectator-action}
\end{equation}
where $m_\chi$ is the spectator mass, $\xi_\chi$ is its nonminimal curvature coupling, and $R_{\mathsf M}$ is the background Ricci scalar. The spectator approximation neglects the contribution of \(\chi\) to the background equations. We keep \(m_\chi\) and \(\xi_\chi\) fixed in both backgrounds. The calculation therefore isolates the effect of the curvature-scalar dynamics on one common particle species. After the field redefinition \(v_{\mathsf M}=a_{\mathsf M}\chi\), the quadratic spectator action takes the canonical oscillator form
\begin{equation}
    S_{\chi,\mathsf{M}}^{(2)}=\frac12\int d\eta\,d^3k
 \left(|v_{\mathsf{M},k}'|^2-\omega_{\mathsf{M},k}^2|v_{\mathsf{M},k}|^2\right),
 \label{eq-canonical-action}
\end{equation}
with the model-dependent frequency
\begin{equation}
\begin{split}
    & \omega_{\mathsf{M},k}^2=k^2+a_{\mathsf{M}}^2m_\chi^2
 +(6\xi_\chi-1)\frac{a_{\mathsf{M}}''}{a_{\mathsf{M}}},
\\&
 ~~~~~~~\frac{a_{\mathsf{M}}''}{a_{\mathsf{M}}}
 =a_{\mathsf{M}}^2H_{\mathsf{M}}^2(2-\epsilon_{\mathsf{M}}),
 \label{eq-common-frequency}
\end{split}
\end{equation}
where the three terms in the squared frequency represent the comoving momentum, spectator mass, and curvature contributions, respectively. The last relation expresses the curvature pump in terms of the expansion rate and the first Hubble slow-roll parameter. In the massless conformal limit, \(m_\chi=0\) and \(\xi_\chi=1/6\). The effective frequency then reduces to \(\omega_{\mathsf{M},k}=k\). It is time independent, so gravitational particle production does not occur. We choose the frequency at the initial time as the constant reference frequency \(\Omega_{\mathsf{M},k}=\omega_{\mathsf{M},k}(\eta_{\mathsf{M},i})\). The initial time \(\eta_{\mathsf{M},i}\) lies in the adiabatic in region. The corresponding ladder operators are defined by
\begin{equation}
\begin{split}
    &~~~~~~ \hat v_{\mathsf{M},\mathbf k}
 =\frac{\hat a_{\mathsf{M},\mathbf k}+\hat a_{\mathsf{M},-\mathbf k}^{\dagger}}
 {\sqrt{2\Omega_{\mathsf{M},k}}},\\&
 \hat\pi_{\mathsf{M},\mathbf k}
 =-i\sqrt{\frac{\Omega_{\mathsf{M},k}}{2}}
 \left(\hat a_{\mathsf{M},\mathbf k}-\hat a_{\mathsf{M},-\mathbf k}^{\dagger}\right),
 \label{eq-ladder-definition}
\end{split}
\end{equation}
where the ladder operators refer to the fixed initial oscillator basis and $\hat\pi_{\mathsf M,\mathbf k}$ is the canonical momentum of the rescaled spectator field. Substitution of these operators into the canonical Hamiltonian gives the following Hamiltonian for the pair \((\mathbf k,-\mathbf k)\)
\begin{equation}
 \begin{split}
 \hat H_{\mathsf{M},\mathbf k}&=A_{\mathsf{M},k}
 \left(\hat N_{\mathsf{M},\mathbf k}+\hat N_{\mathsf{M},-\mathbf k}+1\right)\\
 &+B_{\mathsf{M},k}
 \left(\hat a_{\mathsf{M},\mathbf k}^{\dagger}\hat a_{\mathsf{M},-\mathbf k}^{\dagger}
 +\hat a_{\mathsf{M},\mathbf k}\hat a_{\mathsf{M},-\mathbf k}\right),
 \end{split}
 \label{eq-pair-hamiltonian}
\end{equation}
where \(A_{\mathsf{M},k}=(\Omega_{\mathsf{M},k}^2+\omega_{\mathsf{M},k}^2)/(2\Omega_{\mathsf{M},k})\) and \(B_{\mathsf{M},k}=(\omega_{\mathsf{M},k}^2-\Omega_{\mathsf{M},k}^2)/(2\Omega_{\mathsf{M},k})\). The unit term in the two-mode Hamiltonian~\eqref{eq-pair-hamiltonian} multiplies the identity operator and represents the zero-point contribution of the two modes. Our reference choice gives \(B_{\mathsf{M},k}(\eta_{\mathsf{M},i})=0\), but it does not make the mixing coefficient vanish at later times. The exit from inflation changes \(\omega_{\mathsf{M},k}\) and hence generates a nonzero \(B_{\mathsf{M},k}\). An instantaneous oscillator basis describes the same mixing through a term proportional to \(\omega_{\mathsf{M},k}'/\omega_{\mathsf{M},k}\) \cite{Albrecht:1992kf,Dabrowski:2016tsx}. The normalized mode function obeys
\begin{equation}
 u_{\mathsf{M},k}''+\omega_{\mathsf{M},k}^2u_{\mathsf{M},k}=0,
 \quad
 u_{\mathsf{M},k}u_{\mathsf{M},k}^{*\prime}
 -u_{\mathsf{M},k}'u_{\mathsf{M},k}^*=i,
 \label{eq-mode-equation}
\end{equation}
where $u_{\mathsf M,k}$ is the normalized spectator mode function. The Wronskian condition preserves the canonical commutation relation during evolution.

\subsection{Bogoliubov transformation and particle occupation}

In any interval where \(\omega_{\mathsf{M},k}^2>0\), we introduce the first-order adiabatic basis
\begin{equation}
 f_{\mathsf{M},k}=\frac{e^{-i\theta_{\mathsf{M},k}}}
 {\sqrt{2\omega_{\mathsf{M},k}}},
 \quad
 \theta_{\mathsf{M},k}'=\omega_{\mathsf{M},k},
 \label{eq-wkb-basis}
\end{equation}
where $\theta_{\mathsf M,k}$ is the accumulated oscillator phase and $f_{\mathsf M,k}$ is the positive-frequency basis function. Expanding the exact solution in this basis gives the Bogoliubov decomposition
\begin{equation}
 u_{\mathsf{M},k}=\alpha_{\mathsf{M},k}f_{\mathsf{M},k}
 +\beta_{\mathsf{M},k}f_{\mathsf{M},k}^*,
 \quad
 |\alpha_{\mathsf{M},k}|^2-|\beta_{\mathsf{M},k}|^2=1,
 \label{eq-bogoliubov-transform}
\end{equation}
where $\alpha_{\mathsf M,k}$ and $\beta_{\mathsf M,k}$ are the positive- and negative-frequency amplitudes, respectively. Their normalization preserves the bosonic commutation relation. The mode equation then yields the coupled evolution equations
\begin{equation}
 \alpha_{\mathsf{M},k}'=\frac{\omega_{\mathsf{M},k}'}{2\omega_{\mathsf{M},k}}
 e^{2i\theta_{\mathsf{M},k}}\beta_{\mathsf{M},k},
 \quad
 \beta_{\mathsf{M},k}'=\frac{\omega_{\mathsf{M},k}'}{2\omega_{\mathsf{M},k}}
 e^{-2i\theta_{\mathsf{M},k}}\alpha_{\mathsf{M},k},
 \label{eq-bogoliubov-evolution}
\end{equation}
where the factor $\omega_{\mathsf M,k}^{\prime}/(2\omega_{\mathsf M,k})$ controls the mixing amplitude and the exponential factors encode the relative oscillator phase. The interplay between these factors determines the instantaneous occupation.
The adiabatic basis~\eqref{eq-wkb-basis}, Bogoliubov decomposition~\eqref{eq-bogoliubov-transform}, and coefficient evolution~\eqref{eq-bogoliubov-evolution} define the particle-production route. At finite time, the selected basis gives the instantaneous occupation \(n^{(B)}_{\mathsf{M},k}(\eta)=|\beta_{\mathsf{M},k}(\eta)|^2\), which grows during intervals of nonadiabatic frequency evolution. In the late adiabatic regime, this quantity gives the out-mode occupation used below. The superscript \((B)\) distinguishes the Bogoliubov result from the independently integrated squeezed-state route.

The Bogoliubov coefficient~\eqref{eq-bogoliubov-evolution} can be integrated directly when \(\omega_{\mathsf{M},k}^2\) remains positive. If the frequency squared becomes nonpositive for a finite interval, the adiabatic basis is not available there. We then evolve the regular mode equation~\eqref{eq-mode-equation} across the interval and project the resulting solution onto the positive- and negative-frequency basis only after an adiabatic out region has been recovered. This projection gives
\begin{equation}
 \beta_{\mathsf{M},k}^{\mathrm{out}}
 =-\frac{i e^{-i\theta_{\mathsf{M},k}}}
 {\sqrt{2\omega_{\mathsf{M},k}}}
 \left[u_{\mathsf{M},k}'
 +\left(i\omega_{\mathsf{M},k}
 +\frac{\omega_{\mathsf{M},k}'}{2\omega_{\mathsf{M},k}}\right)
 u_{\mathsf{M},k}\right]_{\eta_{\mathsf{M},\mathrm{out}}},
 \label{eq-beta-out}
\end{equation}
where $\eta_{\mathsf M,\mathrm{out}}$ denotes the late projection time and the derivative term in the bracket accounts for the time dependence of the WKB normalization. The adiabatic in vacuum fixes \(\alpha_{\mathsf{M},k}(\eta_{\mathsf{M},i})=1\) and \(\beta_{\mathsf{M},k}(\eta_{\mathsf{M},i})=0\). For direct mode evolution, the same state is imposed through \(u_{\mathsf{M},k}(\eta_{\mathsf{M},i})=[2\omega_{\mathsf{M},k}(\eta_{\mathsf{M},i})]^{-1/2}\) and \(u_{\mathsf{M},k}'(\eta_{\mathsf{M},i})=-[i\omega_{\mathsf{M},k}+\omega_{\mathsf{M},k}'/(2\omega_{\mathsf{M},k})]_{\eta_{\mathsf{M},i}}u_{\mathsf{M},k}(\eta_{\mathsf{M},i})\). These data include the first-order WKB correction and are consistent with the Wronskian normalization of the mode equation~\eqref{eq-mode-equation}.

The in and out particle bases are defined in adiabatic regions where \(\omega_{\mathsf{M},k}^{2}>0\) and \({\cal A}_{\mathsf{M},k}=|\omega_{\mathsf{M},k}'/\omega_{\mathsf{M},k}^{2}|\ll1\). The intermediate evolution contains the nonadiabatic transition. The out occupation is
\begin{equation}
 n_{\mathsf{M},k}^{\mathrm{out}}
 =\left|\beta_{\mathsf{M},k}(\eta_{\mathsf{M},\mathrm{out}})\right|^2,
 \label{eq-number-general}
\end{equation}
where the out occupation is the mean particle count of one resolved momentum mode in the selected out basis. The adiabatic out basis separates the produced-particle spectrum from the preceding nonadiabatic mode mixing \cite{Birrell:1982ix,Kolb:2023ydq}. After an adiabatic out region has been reached, the physical densities are
\begin{equation}
\begin{split}
     &~~~n_{\chi,\mathsf{M}}^{\mathrm{out}}
 =\frac{1}{2\pi^2a_{\mathsf{M}}^3}
 \int_0^\infty dk\,k^2n_{\mathsf{M},k}^{\mathrm{out}},
 \\&
 \rho_{\chi,\mathsf{M}}^{\mathrm{out}}
 =\frac{1}{2\pi^2a_{\mathsf{M}}^4}
 \int_0^\infty dk\,k^2\omega_{\mathsf{M},k}n_{\mathsf{M},k}^{\mathrm{out}},
 \label{integrated_density}
\end{split}
\end{equation}
where $k^2dk/(2\pi^2)$ is the isotropic momentum measure and $\omega_{\mathsf M,k}/a_{\mathsf M}$ is the physical mode energy. The scale-factor powers convert the comoving integrals into physical densities. The spectator approximation requires \(\rho_{\chi,\mathsf{M}}^{\mathrm{out}}\ll3M_{\mathrm{Pl}}^2H_{\mathsf{M}}^2\). Integration over the momentum spectrum then gives the corresponding particle and energy densities.

\subsection{Motivating gravitational actions and prescribed benchmark histories}

The actions below define the vacuum-curvature and curvature-scalar theories and identify their background degrees of freedom. During inflation, the slow-roll approximation can reduce the homogeneous field equations when the potential dominates and the field acceleration is small. After slow roll ends, the kinetic terms and potential gradients must be retained to describe the oscillatory dynamics and any subsequent energy transfer. In the present numerical analysis, however, we prescribe the scale-factor profile~\eqref{eq-benchmark-background} rather than solving the background equations~\eqref{eq-FR-background} and~\eqref{eq-FRP-background}. The parameters in this profile are benchmark inputs motivated by scalaron and curvature-scalar dynamics. They are not derived from the actions, and the resulting curves should therefore be interpreted as particle-production responses to two specified expansion histories. They do not constitute self-consistent background predictions of the two gravitational theories.

\noindent\(\mathsf M=\mathrm{FR}\).\quad

Vacuum \(F(R)\) inflation is described by the Starobinsky action
\begin{equation}
 S_{\mathrm{FR}}=\frac{M_{\mathrm{Pl}}^2}{2}
 \int d^4x\sqrt{-g_{\mathrm{FR}}}
 \left(R_{\mathrm{FR}}+\frac{R_{\mathrm{FR}}^2}{6M_{\mathrm{FR}}^2}\right),
 \label{eq-FR-action}
\end{equation}
where $M_{\mathrm{FR}}$ sets the scalaron mass scale and the quadratic curvature term supplies the additional gravitational degree of freedom. We use \(M_{\mathrm{FR}}=1.3\times10^{-5}M_{\mathrm{Pl}}\) and choose the inflationary initial value from \(N_{\mathrm{FR}}=55\) \cite{Starobinsky:1980te,DeFelice:2010aj}. The regular scalar--tensor branch is parameterized by \(\Phi_{\mathrm{FR}}=1+R_{\mathrm{FR}}/(3M_{\mathrm{FR}}^2)\) and by the canonical scalaron \(\varphi_{\mathrm{FR}}=\sqrt{3/2}M_{\mathrm{Pl}}\ln\Phi_{\mathrm{FR}}\). In the Einstein frame, the scalaron potential and the exact homogeneous equations form the closed system
\begin{equation}
\begin{aligned}
&U_{\mathrm{FR}}=\frac34M_{\mathrm{Pl}}^2M_{\mathrm{FR}}^2
 \left(1-e^{-\sqrt{2/3}\,\varphi_{\mathrm{FR}}/M_{\mathrm{Pl}}}\right)^2,\\&
3M_{\mathrm{Pl}}^2H_{E,\mathrm{FR}}^2=\frac12\dot\varphi_{\mathrm{FR}}^2+U_{\mathrm{FR}},\\ &
\ddot\varphi_{\mathrm{FR}}+3H_{E,\mathrm{FR}}\dot\varphi_{\mathrm{FR}}
+U_{\mathrm{FR},\varphi}=0,
\end{aligned}
\label{eq-FR-background}
\end{equation}
where the scalaron potential governs the restoring force and the Hubble term governs the damping of its homogeneous motion. The dot denotes Einstein-frame cosmic time. These exact equations retain the potential and kinetic energy beyond the slow-roll regime. They can describe scalaron oscillations after inflation, but they are not numerically solved to generate the benchmark figures below. Since conformal time is invariant under this frame transformation, the Jordan quantities seen by the spectator would follow from
\begin{equation}
\begin{split}
     &~~~~~~~~~~a_{E,\mathrm{FR}}=\sqrt{\Phi_{\mathrm{FR}}}\,a_{\mathrm{FR}},
 \\&
 H_{\mathrm{FR}}=\sqrt{\Phi_{\mathrm{FR}}}
 \left(H_{E,\mathrm{FR}}-\frac{1}{2\Phi_{\mathrm{FR}}}
 \frac{d\Phi_{\mathrm{FR}}}{dt_E}\right).
 \label{eq-FR-frame}
\end{split}
\end{equation}
where the conformal factor $\Phi_{\mathrm{FR}}$ relates the Einstein and Jordan geometries. Its time derivative contributes to the transformation of the Hubble rate. The Jordan scale factor would fix \(\omega_{\mathrm{FR},k}\) through the spectator-frequency relation~\eqref{eq-common-frequency}. The numerical reference instead uses the prescribed FR benchmark. Scalaron and curvature oscillations motivate its qualitative form \cite{Dorsch:2024nan,Dorsch:2026ref}.

\noindent\(\mathsf M=\mathrm{FRP}\).\quad

We use the Higgs--\(R^2\) action
\begin{equation}
 \begin{split}
 S_{\mathrm{FRP}}=&\int d^4x \sqrt{-g_{\mathrm{FRP}}}\Bigg[
\frac{M_{\mathrm{Pl}}^2}{2}
 \left(1+\frac{\xi_{\mathrm{FRP}}\phi_{\mathrm{FRP}}^2}{M_{\mathrm{Pl}}^2}\right)R_{\mathrm{FRP}}
 \\
 &+\frac{\xi_{s,\mathrm{FRP}}}{4}R_{\mathrm{FRP}}^2-\frac12(\partial\phi_{\mathrm{FRP}})^2
 -\frac{\lambda_{\mathrm{FRP}}}{4}\phi_{\mathrm{FRP}}^4\Bigg],
 \end{split}
 \label{eq-FRP-action}
\end{equation}
where the curvature and scalar sectors jointly motivate the oscillatory benchmark considered below. We take \(N_{\mathrm{FRP}}=55\), \(\lambda_{\mathrm{FRP}}=0.013\), and \(\xi_{\mathrm{FRP}}=10^3\). The amplitude normalization \(\xi_{s,\mathrm{FRP}}+\xi_{\mathrm{FRP}}^2/\lambda_{\mathrm{FRP}}\simeq2.0\times10^9\) gives \(\xi_{s,\mathrm{FRP}}\simeq1.92\times10^9\) \cite{Kaiser:2010ps,Gong:2011uw,Pineda:2024olh}. We also define \(b=\sqrt{2/3}/M_{\mathrm{Pl}}\) and \(\Omega_{\mathrm{FRP}}^2=e^{b\varphi_{\mathrm{FRP}}}\). The Einstein-frame fields \(\Phi^I=(\varphi_{\mathrm{FRP}},\phi_{\mathrm{FRP}})\) have the field-space metric \(G_{IJ}=\mathrm{diag}(1,e^{-b\varphi_{\mathrm{FRP}}})\) and the potential
\begin{equation}
 \begin{split}
 U_{\mathrm{FRP}}&=e^{-2b\varphi_{\mathrm{FRP}}}\Bigg[
 \frac{\lambda_{\mathrm{FRP}}}{4}\phi_{\mathrm{FRP}}^4
 \\&+\frac{M_{\mathrm{Pl}}^4}{4\xi_{s,\mathrm{FRP}}}
 \left(e^{b\varphi_{\mathrm{FRP}}}-1
 -\frac{\xi_{\mathrm{FRP}}\phi_{\mathrm{FRP}}^2}{M_{\mathrm{Pl}}^2}\right)^2\Bigg].
 \end{split}
 \label{FRP_potential}
\end{equation}
where the quartic term describes the scalar self-interaction and the squared term couples the scalaron to the scalar field in the Einstein frame. The covariant field-space equation and the Friedmann constraint determine the exact background evolution
\begin{equation}
\begin{split}
    & D_t\dot\Phi^I+3H_{E,\mathrm{FRP}}\dot\Phi^I+G^{IJ}U_{\mathrm{FRP},J}=0,
 \\&
 ~~3M_{\mathrm{Pl}}^2H_{E,\mathrm{FRP}}^2
 =\frac12G_{IJ}\dot\Phi^I\dot\Phi^J+U_{\mathrm{FRP}},
 \label{eq-FRP-background}
\end{split}
\end{equation}
where $D_t$ denotes the field-space covariant time derivative and $G^{IJ}$ raises the index of the potential gradient. The Friedmann constraint includes both field-space kinetic energy and potential energy.
The exact background equations retain the potential, field-space kinetic energy, and potential gradients after slow roll ends. A dynamical calculation would obtain the Jordan scale factor from \(a_{E,\mathrm{FRP}}=\Omega_{\mathrm{FRP}}a_{\mathrm{FRP}}\). Here the spectator instead evolves on the prescribed FRP benchmark. Its pump term \(a_{\mathrm{FRP}}''/a_{\mathrm{FRP}}\) is calculated from that benchmark, so the resulting occupation is conditional on the selected transition profile.

\subsection{Three-stage background and global e-folding coordinate}
\label{sec-numerical}

The analytic equations use conformal time \(\eta\). Its definition \(d\eta=dt/a\) is unchanged across the transition, although the functional form of \(a(\eta)\) differs between the accelerated, oscillatory, and radiation-like branches. The smooth interpolation keeps \(a\) and \(a'\) continuous. We define \(a_{\mathsf M,\mathrm{end}}=a_{\mathsf M}(0)\) at the central inflation exit surface. The dimensionless time and momentum are
\begin{equation}
\begin{split}
&\tau_{\mathsf M}=a_{\mathsf M,\mathrm{end}}H_{\mathsf M,\mathrm{ref}}
(\eta-\eta_{\mathsf M,\mathrm{end}}),
\quad
\kappa=\frac{k}{a_{\mathsf M,\mathrm{end}}H_{\mathsf M,\mathrm{ref}}},\\
&{\cal N}_{\mathsf M}=\ln\!\left[\frac{a_{\mathsf M}(\tau_{\mathsf M})}{a_{\mathsf M}(0)}\right],
\quad
\frac{d}{d\eta}=a_{\mathsf M,\mathrm{end}}H_{\mathsf M,\mathrm{ref}}
\frac{d}{d\tau_{\mathsf M}}.
 \label{eq-tau-interval}
\end{split}
\end{equation}
The global e-folding number \({\cal N}_{\mathsf M}=\ln[a_{\mathsf M}/a_{\mathsf M,\mathrm{end}}]\) is independent of whether cosmic or conformal time is used. It remains continuous through all three stages. We take \(\tau_{\mathrm{end}}=0\), \(\tau_{\mathrm{pre}}=12\), and \(\tau_{\mathrm{out}}=40\). The three consecutive plot intervals are \([-6,0]\), \([0,12]\), and \([12,40]\). They meet at the nominal inflation exit and the transition to the radiation-like background. The integration itself always starts at \(\tau_i=-6\). The boundary at 12 is imposed by the matching prescription. It is not a dynamically derived completion of reheating. The extended momentum-spectrum comparison in Fig.~\ref{fig-out-spectra} uses the same prescribed background at later projection times \(\tau=50\) and 60. The three-stage time series end at \(\tau=40\).

We take \(\xi_\chi=0\) and \(m_\chi=10^{-5}M_{\mathrm{Pl}}\) in both histories. The mode plots use \(\kappa=2.5\), whereas the finite-band comparisons in Figs.~\ref{fig-comoving-number} and \ref{fig-finite-band-comparison} integrate \(1.25\leq\kappa\leq12\) \cite{Dorsch:2024nan,Pineda:2024olh}. The negative interval is chosen as the adiabatic in region for the modes considered. The first positive interval resolves the coherent oscillations imposed in the preheating benchmark. The final interval approaches a radiation-like expansion in which the selected modes can become adiabatic. The existence of this radiation-like scale factor does not by itself imply that the produced spectator has decayed or that a thermal radiation bath has formed.

For the numerical illustration, we prescribe a smoothly matched benchmark scale factor. It is not obtained by solving the gravitational background equations. Its interpolation and oscillation parameters specify the assumed history
\begin{equation}
    \begin{split}
         {\cal S}_{1}(\tau)&=\frac12\left[1+\tanh\!\left(\frac{\tau-\tau_1}{\Delta\tau_1}\right)\right],
 \quad \Delta\tau_1=0.15,\quad \tau_1=0.10,\\
         {\cal S}_{2}(\tau)&=\frac12\left[1+\tanh\!\left(\frac{\tau-\tau_{\mathrm{pre}}}{\Delta\tau_2}\right)\right],
 \quad \Delta\tau_2=0.60,
 \label{eq-smooth-window}
    \end{split}
\end{equation}
where $\Delta\tau_1$ and $\Delta\tau_2$ set the widths of the two smooth transitions. To construct a continuous expansion history across the three cosmological stages, we introduce two smooth transition functions. They interpolate between the inflationary, preheating, and radiation-like branches without introducing abrupt changes in the scale factor or its evolution. Using these transition functions, the logarithm of the scale factor is specified by the following three background branches:
\begin{equation}
    \begin{split}
 \ell_{\mathsf{M}}^{\mathrm{inf}}(\tau)
 &=\tau-\frac{s_{\mathsf{M}}}{3}\tau^3,
 \\ 
 \ell_{\mathsf{M}}^{\mathrm{pre}}(\tau)
 &=\ln\!\left(1+\tau+\frac{\tau^2}{2}\right)
 +\delta_{\mathsf{M}}\frac{\tau^3}{\sqrt{1+\tau^6}}
 e^{-\gamma_{\mathsf{M}}\tau}\sin(\nu_{\mathsf{M}}\tau),
 \\ 
 \ell_{\mathsf M}^{\mathrm{rad}}(\tau)
 &=\ell_{\mathsf M}^{\mathrm{pre}}(\tau_{\mathrm{pre}})
 +\operatorname{arsinh}\!\left[{\cal H}_{\mathsf M,\mathrm{pre}}
 (\tau-\tau_{\mathrm{pre}})\right],
 \label{eq-background-branches}
    \end{split}
\end{equation}
where the three functions are the logarithmic scale-factor branches. The damped sinusoidal term specifies the oscillatory modulation during preheating. The interpolated background is
\begin{equation}
\begin{split}
     a_{\mathsf{M}}(\tau)=
 \exp\!\Big\{[1-{\cal S}_{2}(\tau)]\big[[1-{\cal S}_{1}(\tau)]\ell_{\mathsf{M}}^{\mathrm{inf}}(\tau)
 \\+{\cal S}_{1}(\tau)\ell_{\mathsf{M}}^{\mathrm{pre}}(\tau)\big]
 +{\cal S}_{2}(\tau)\ell_{\mathsf M}^{\mathrm{rad}}(\tau)\Big\},
 \label{eq-benchmark-background}
\end{split}
\end{equation}
where \({\cal H}_{\mathsf M,\mathrm{pre}}=d\ell_{\mathsf M}^{\mathrm{pre}}/d\tau|_{\tau_{\mathrm{pre}}}\). The first window connects inflation with the matter-like oscillatory preheating branch. The second window connects this branch with an effective radiation background. The inflationary branch has
\begin{equation}
 {\cal H}_{\mathsf{M}}=1-s_{\mathsf{M}}\tau^2,
 \quad
 \epsilon_{\mathsf{M}}
 =1+\frac{2s_{\mathsf{M}}\tau}
 {(1-s_{\mathsf{M}}\tau^2)^2},
 \label{eq-benchmark-epsilon}
\end{equation}
and therefore reaches \(\epsilon_{\mathsf{M}}=1\) at \(\tau=0\). The complete interpolated background obeys \(\epsilon_{\mathsf M}=1-(d^2\ln a_{\mathsf M}/d\tau^2)/(d\ln a_{\mathsf M}/d\tau)^2\). With the switching center \(\tau_1=0.10\), its first exit crossing is at \(\tau\simeq0\) for both benchmarks. The shift prevents spurious earlier crossings created by mixing the two branches. The nonoscillatory part of the second branch approaches \(a\propto\tau^2\). It represents the averaged matter-like expansion generated by a coherently oscillating massive degree of freedom. The last branch is asymptotically linear in conformal time on its expanding side, as expected for radiation domination. The out interpretation requires the adiabaticity and occupation to stabilize for the displayed momentum. This effective matching describes a radiation-like expansion at the background level and does not establish microscopic thermalization.

\begin{table}[t]
\centering
\caption{Benchmark parameters for the curvature-scalar model and the vacuum-curvature reference. The reference Hubble scales are given in units of \(M_{\mathrm{Pl}}\).}
\label{tab-preheating-benchmarks}
\begin{ruledtabular}
\begin{tabular}{ccccc}
\(\mathsf{M}\) & \(H_{\mathsf{M},\mathrm{ref}}\)& \(s_{\mathsf{M}}\) & \(\delta_{\mathsf{M}}\) & \((\gamma_{\mathsf{M}},\nu_{\mathsf{M}})\)\\
\hline
\(\mathrm{FR}\)  & \(6.4\times10^{-6}\) & 0.010 & 0.020 & (0.16, 3.0)\\
\(\mathrm{FRP}\) & \(6.0\times10^{-6}\) & 0.012 & 0.045 & (0.11, 4.2)\\
\end{tabular}
\end{ruledtabular}
\end{table}

The parameter \(s_{\mathsf M}\) controls the final accelerated branch. The parameters \(\delta_{\mathsf M}\), \(\gamma_{\mathsf M}\), and \(\nu_{\mathsf M}\) prescribe the oscillation amplitude, damping rate, and frequency. These are benchmark inputs rather than parameters fitted from the gravitational actions. The \(f(R,\phi)\) transition has stronger modulation by construction. Scalar-curvature oscillations motivate the comparison \cite{Pineda:2024olh,Dorsch:2024nan,Dorsch:2026ref}. The resulting hierarchy is not a model-independent prediction.

Each figure uses \({\cal N}_{\mathsf M}=\ln[a_{\mathsf M}(\tau)/a_{\mathsf M}(0)]\) on the horizontal axis. Evaluating the prescribed scale factor~\eqref{eq-benchmark-background} at the transition boundaries gives the endpoint mapping
\begin{equation}
\begin{array}{c|rrrr}
\tau & -6 & 0 & 12 & 40 \\
\hline
{\cal N}_{\mathrm{FR}} & -5.280 & 0 & 4.440 & 6.597 \\
{\cal N}_{\mathrm{FRP}} & -5.136 & 0 & 4.444 & 6.882
\end{array}
\label{eq-stage-efold-boundaries}
\end{equation}
Thus the panels cover the final accelerated interval, respectively \([-5.280,0]\) and \([-5.136,0]\). The oscillatory interval spans \([0,4.440]\) and \([0,4.444]\). The radiation-like continuation spans \([4.440,6.597]\) and \([4.444,6.882]\). The two values at \(\tau=12\) must not be represented by one universal transition e-fold. The common e-fold value \({\cal N}=0\) is the inflationary exit and is outside the third panel. These endpoints describe a phenomenological history. In particular, the prescribed oscillatory interval lasts about 4.44 e-folds, which is a long benchmark rather than an established duration of preheating. The initial point \(\tau=-6\) also samples only the final accelerated era, and adiabaticity at that point must be checked mode by mode. In the normalized coordinate, the mode equation becomes
\begin{equation}
 \frac{d^2u_{\mathsf{M},k}}{d\tau_{\mathsf{M}}^2}
 +\bar\omega_{\mathsf{M},k}^2u_{\mathsf{M},k}=0,
 \quad
 \bar\omega_{\mathsf{M},k}
 =\frac{\omega_{\mathsf{M},k}}
 {a_{\mathsf{M},\mathrm{end}}H_{\mathsf{M},\mathrm{ref}}},
 \label{eq-normalized-mode}
\end{equation}
where $\bar\omega_{\mathsf M,k}$ is the dimensionless effective frequency. This normalization allows the same dimensionless momentum to be used in both benchmark calculations.

\subsection{Bogoliubov amplitude and particle occupation}

\begin{figure*}[!t]
 \centering
 \begin{minipage}[t]{0.32\textwidth}
  \centering
  \includegraphics[width=\linewidth]{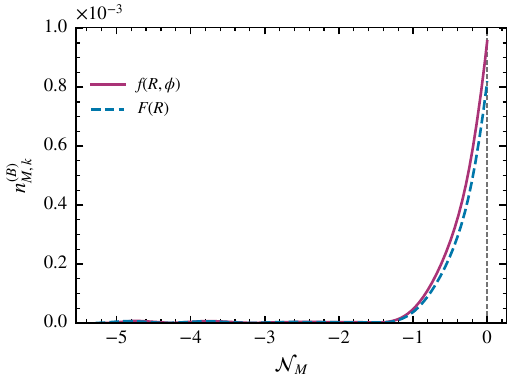}\\[-1mm]
  {\small (a) Final accelerated stage}
 \end{minipage}\hfill
 \begin{minipage}[t]{0.32\textwidth}
  \centering
  \includegraphics[width=\linewidth]{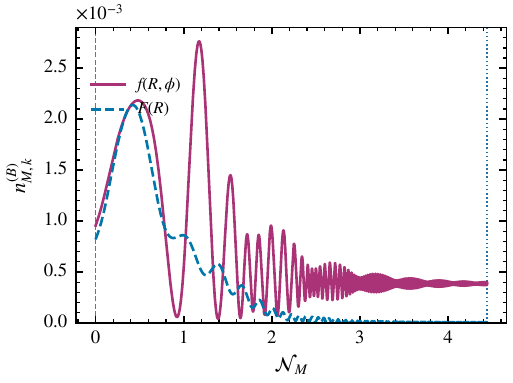}\\[-1mm]
  {\small (b) Oscillatory preheating}
 \end{minipage}\hfill
 \begin{minipage}[t]{0.32\textwidth}
  \centering
  \includegraphics[width=\linewidth]{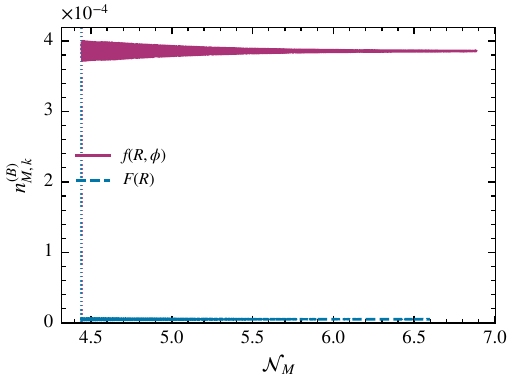}\\[-1mm]
  {\small (c) Radiation-like continuation}
 \end{minipage}
 \caption{Continuous evolution of the instantaneous Bogoliubov mode occupation $n_{\mathsf M,k}^{(B)}=|\beta_{\mathsf M,k}|^2$ across the three prescribed stages. Panel (a) shows the final accelerated interval, $\tau\in[-6,0]$, with $\mathcal N_{\mathrm{FR}}\in[-5.280,0]$ and $\mathcal N_{\mathrm{FRP}}\in[-5.136,0]$. Panel (b) shows the oscillatory preheating interval, $\tau\in[0,12]$, with $\mathcal N_{\mathrm{FR}}\in[0,4.440]$ and $\mathcal N_{\mathrm{FRP}}\in[0,4.444]$. Panel (c) shows the radiation-like continuation, $\tau\in[12,40]$, with $\mathcal N_{\mathrm{FR}}\in[4.440,6.597]$ and $\mathcal N_{\mathrm{FRP}}\in[4.444,6.882]$. Magenta solid and blue dashed curves denote the prescribed $f(R,\phi)$ and vacuum $F(R)$ backgrounds, respectively. The same adiabatic in state is evolved continuously across both boundaries. The occupations in panels (a) and (b) describe the instantaneous mode population in the selected basis. The late plateau in panel (c), together with the band-wide adiabaticity and projection-time checks discussed below, defines the out-mode spectrum used in the relic-abundance calculation. The radiation-like continuation specifies the expansion history, while the radiation entropy is supplied separately.}
 \label{fig-particle-three-stages}
\end{figure*}

The effective frequency and the normalized mode equation~\eqref{eq-normalized-mode} now specify the input for the Bogoliubov calculation. We integrate the Bogoliubov equations continuously from the same adiabatic in state. Fig.~\ref{fig-particle-three-stages} presents the continuous Bogoliubov evolution in three consecutive panels. Panel (a) covers the final accelerated stage, panel (b) shows the prescribed oscillatory preheating interval, and panel (c) displays the subsequent radiation-like continuation. All panels follow the same solution initialized in the adiabatic in vacuum. Neither the state nor the Bogoliubov coefficients are reset at either transition. The horizontal coordinate is the model-dependent e-folding number specified by the model-dependent boundaries in Eq.~\eqref{eq-stage-efold-boundaries}; consequently, the endpoints of the three panels are not identical for the two backgrounds.

Panel (a) shows that the instantaneous occupation is small during most of the final accelerated stage and rises as the background approaches the inflationary exit. For minimal coupling, the time-dependent curvature pump in $\omega_{\mathsf M,k}^2=k^2+a_{\mathsf M}^2m_\chi^2-a_{\mathsf M}''/a_{\mathsf M}$ drives positive- and negative-frequency mixing through $q_{\mathsf M,k}=\omega_{\mathsf M,k}'/(2\omega_{\mathsf M,k})$. The initial vacuum therefore develops a nonzero mode occupation before the exit \cite{Fedderke:2014ura,Dabrowski:2016tsx}. The two benchmark curves separate near the exit, with the prescribed $f(R,\phi)$ history giving the larger response for the selected mode.

Panel (b) follows the same mode through the oscillatory preheating interval. The mixing rate and accumulated phase vary together, and the Bogoliubov equation gives
$d|\beta_{\mathsf M,k}|^2/d\eta=2q_{\mathsf M,k}\operatorname{Re}[e^{-2i\theta_{\mathsf M,k}}\alpha_{\mathsf M,k}\beta_{\mathsf M,k}^{*}]$.
Its phase-dependent sign produces alternating growth and decline through interference between successive nonadiabatic mixing events. The declining segments describe coherent de-squeezing in the selected basis, rather than irreversible particle destruction \cite{Basso:2022tpd}. The larger excursions in the $f(R,\phi)$ benchmark follow from the oscillation amplitude and damping specified in Table~\ref{tab-preheating-benchmarks}.

Panel (c) shows the radiation-like continuation. The curvature pump becomes small, the effective frequency varies slowly, and the adiabaticity parameter $\mathcal A_{\mathsf M,k}=|\omega'_{\mathsf M,k}/\omega_{\mathsf M,k}^{2}|$ remains small over the late interval. Mode mixing is consequently suppressed and the occupation approaches a stable plateau, consistent with the formation of an adiabatic out basis \cite{Cembranos:2023urh,Kolb:2023ydq}. The larger retained occupation in the $f(R,\phi)$ curve records the stronger mixing accumulated in its prescribed earlier history. The radiation-like branch describes expansion; the radiation entropy used below is specified independently.

The three panels therefore show a continuous sequence: gravitational excitation near the inflationary exit, phase-sensitive interference during preheating, and stabilization of the mode occupation during the radiation-like continuation. The band-wide adiabaticity and projection-time results presented below establish the late spectrum used in the relic-abundance calculation.

\subsection{From the out spectrum to a constrained cosmological quantity}
\label{sec-particle-effects}

The three panels display one comoving mode. A stable late value $n_{\mathsf M,k}^{\mathrm{out}}$ is one point of a momentum spectrum and is not itself a cosmological observable. Once an adiabatic out basis has been established and the spectrum is stable over the momenta of interest, momentum integration gives the comoving number and energy densities in~\eqref{integrated_density}. Neither a larger transient peak in panel (b) nor a larger plateau at one selected momentum guarantees a larger integrated density. The full spectral shape, the spectator mass, and the expansion history all contribute \cite{Chung:1998zb,Ema:2018ucl,Kolb:2020fwh,Kolb:2023ydq}. The subsequent stability and cosmological role of $\chi$ then determine whether this number can be converted into a relic-abundance constraint.

For the stable-particle branch, the quantity to follow during the production stage is the comoving number density. With the normalization \(a_{\mathsf M,\mathrm{end}}=1\), its definition and its e-fold derivative follow from the momentum-space density definition~\eqref{integrated_density} and the Bogoliubov evolution law~\eqref{eq-bogoliubov-evolution}
\begin{equation}
 \mathscr N_{\chi,\mathsf M}({\cal N}_{\mathsf M})
 \equiv a_{\mathsf M}^3 n_{\chi,\mathsf M}
 =\frac{1}{2\pi^2}\int_0^\infty dk\,k^2
 |\beta_{\mathsf M,k}|^2,
 \label{eq-comoving-number-evolution}
\end{equation}
where the momentum integral counts individual spectator particles per comoving volume. The evolution of the comoving particle number is governed by the time dependence of the Bogoliubov coefficients. Differentiating the integrated occupation spectrum with respect to the e-folding number and using the Bogoliubov evolution equations gives
\begin{equation}
 \begin{split}
 \frac{d\mathscr N_{\chi,\mathsf M}}{d{\cal N}_{\mathsf M}}
 &=\frac{1}{\pi^2}\int_0^\infty dk\,k^2 \operatorname{Re}\!\left[
 \beta_{\mathsf M,k}^*\frac{q_{\mathsf M,k}} {a_{\mathsf M}H_{\mathsf M}}
 e^{-2i\theta_{\mathsf M,k}}\alpha_{\mathsf M,k}\right],
 \end{split}
 \label{eq-comoving-number-derivative}
\end{equation}
in which, \(d{\cal N}_{\mathsf M}/d\eta=a_{\mathsf M}H_{\mathsf M}\),  $q_{\mathsf M,k}=\frac{\omega_{\mathsf M,k}'}
 {2\omega_{\mathsf M,k}}$, and a prime still denotes a conformal-time derivative. The comoving-number evolution relation~\eqref{eq-comoving-number-derivative} is an identity within the selected instantaneous basis. Its right-hand side can have either sign because the mixing amplitudes interfere coherently. It is not a positive classical collision term or, during the nonadiabatic interval, a basis-independent particle-production rate. To evaluate either integral numerically, the fixed-\(\kappa\) calculation displayed in Fig.~\ref{fig-particle-three-stages} must be repeated for a momentum grid. The conversion between the dimensionless grid and the comoving integration variable is \(k=a_{\mathsf M,\mathrm{end}}H_{\mathsf M,\mathrm{ref}}\kappa\), with the corresponding Jacobian applied separately to each background \cite{Kolb:2023ydq,Ling:2021zlj}.

\begin{figure}[!t]
 \centering
 \includegraphics[width=0.95\linewidth]{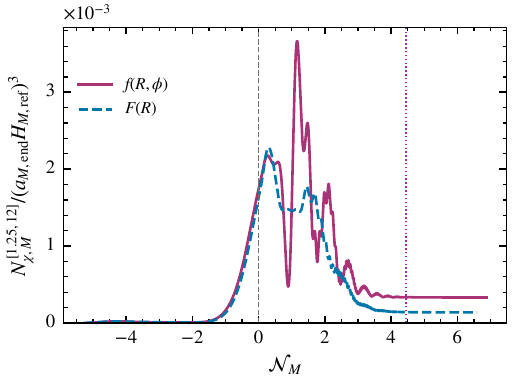}
 \caption{Finite-band comoving spectator number in the \(f(R,\phi)\) and vacuum \(F(R)\) benchmarks. The vertical axis shows \(\mathscr N_{\chi,\mathsf M}^{[1.25,12]}/(a_{\mathsf M,\mathrm{end}}H_{\mathsf M,\mathrm{ref}})^3\), obtained by integrating \(\kappa\in[1.25,12]\). The horizontal axis is the model-dependent e-fold number \({\cal N}_{\mathsf M}\). The vertical dashed lines mark the inflationary exit and the end of the prescribed oscillatory interval. The late levels are finite-band plateaus on the displayed interval.}
 \label{fig-comoving-number}
\end{figure}

After a common adiabatic out regime has been identified over the momenta contributing to the integral, assume that \(\chi\) is stable and its comoving number is conserved. The evolution then obeys
\begin{equation}
 \frac{d\mathscr N_{\chi,\mathsf M}}{d{\cal N}_{\mathsf M}}=0,
 \quad
 n_{\chi,\mathsf M}({\cal N}_{\mathsf M})
 =n_{\chi,\mathsf M}^{\rm out}
 e^{-3({\cal N}_{\mathsf M}-{\cal N}_{\mathsf M,\rm out})}.
 \label{eq-stable-number-dilution}
\end{equation}
The momentum-integrated comoving number connects the single-mode occupation in Fig.~\ref{fig-particle-three-stages} to a number density. Fig.~\ref{fig-comoving-number} evaluates the finite-band integral over $1.25\leq\kappa\leq12$. During the nonadiabatic stages it is an integral of instantaneous basis-dependent occupations; only its late, adiabatic and projection-stable value can be interpreted as a finite-band out comoving number. With \(k=a_{\mathsf M,\mathrm{end}}H_{\mathsf M,\mathrm{ref}}\kappa\), its vertical coordinate is \(\mathscr N_{\chi,\mathsf M}^{[1.25,12]}/(a_{\mathsf M,\mathrm{end}}H_{\mathsf M,\mathrm{ref}})^3=(2\pi^2)^{-1}\int_{1.25}^{12}d\kappa\,\kappa^2|\beta_{\mathsf M,k}|^2\). The normalization makes each finite-band density dimensionless. Because \(H_{\mathsf M,\mathrm{ref}}\) differs between the backgrounds, the same \(\kappa\) limits correspond to different comoving \(k\) limits. The plotted values compare dimensionless benchmark responses. A comparison of physical number densities retains each factor \((a_{\mathsf M,\mathrm{end}}H_{\mathsf M,\mathrm{ref}})^3\).

Fig.~\ref{fig-comoving-number} shows the finite-band comoving number obtained by integrating the mode occupation over $1.25\leq\kappa\leq12$. It rises near the inflationary exit, develops phase-dependent oscillations during preheating, and approaches a late plateau as mode mixing weakens. The larger excursions and higher normalized plateau in the $f(R,\phi)$ benchmark reflect the parameters of that prescribed history. The late-time adiabaticity and projection-time checks establish the plateau as the finite-band out contribution. The corresponding independently calculated complexity integral is compared with this result in Fig.~\ref{fig-finite-band-comparison}.

\begin{figure}[!t]
 \centering
\includegraphics[width=0.95\linewidth]{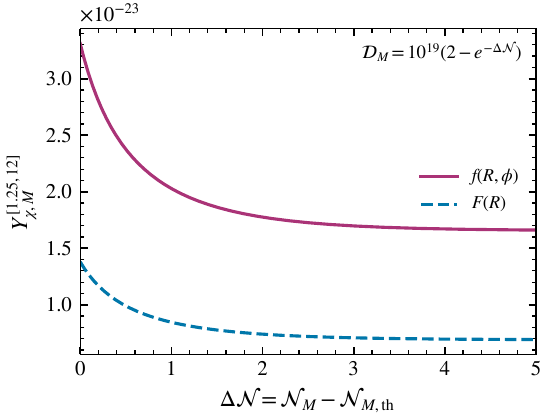}
 \caption{Finite-band yield of the stable spectator for a specified entropy history. The vertical coordinate is $Y_{\chi,\mathsf M}^{[1.25,12]}$ and the horizontal coordinate is $\Delta{\cal N}={\cal N}_{\mathsf M}-{\cal N}_{\mathsf M,\mathrm{th}}$. The illustrative entropy input is $\mathcal D_{\mathsf M}(\Delta{\cal N})=10^{19}(2-e^{-\Delta{\cal N}})$ for both backgrounds. Magenta is the prescribed $f(R,\phi)$ history and dashed blue is the vacuum $F(R)$ reference. Each numerator is obtained from its own finite-band late occupation. The bath evolution is specified separately from the background mode calculation.}
 \label{fig-band-yield}
\end{figure}

An entropy density can be assigned after a thermal radiation bath exists. Define the comoving radiation entropy \(\Sigma_{R,\mathsf M}=a_{\mathsf M}^3s_{R,\mathsf M}\) and the spectator yield \(Y_{\chi,\mathsf M}=n_{\chi,\mathsf M}/s_{R,\mathsf M}=\mathscr N_{\chi,\mathsf M}/\Sigma_{R,\mathsf M}\). Differentiation gives a separate evolution
\begin{equation}
 \begin{split}
 \frac{dY_{\chi,\mathsf M}}{d{\cal N}_{\mathsf M}}
 =\frac{1}{\Sigma_{R,\mathsf M}}
 \frac{d\mathscr N_{\chi,\mathsf M}}{d{\cal N}_{\mathsf M}}-Y_{\chi,\mathsf M}
 \frac{d\ln\Sigma_{R,\mathsf M}}{d{\cal N}_{\mathsf M}},
 \end{split}
 \label{eq-yield-evolution}
\end{equation}
where the first term describes changes in the comoving spectator population and the second describes dilution by comoving radiation entropy. This equation applies only where \(s_R\) is physically defined. Continued entropy injection can change the yield even when the spectator number is conserved. Once number-changing processes have ceased and comoving radiation entropy is conserved, \(dY_{\chi,\mathsf M}/d{\cal N}_{\mathsf M}=0\). The late yield is then related to the present-day relic parameter by
\begin{equation}
 \Omega_{\chi,\mathsf M}h^2
 =\frac{m_\chi s_0}{\rho_{c,0}/h^2}
 Y_{\chi,\mathsf M}^{\rm late},
 \label{eq-relic-from-yield}
\end{equation}
where the late yield converts the conserved spectator population into a present density through the spectator mass and present radiation entropy density. The relic-density relation~\eqref{eq-relic-from-yield} applies once the late yield and entropy history have been specified. For a conserved comoving spectator number, the ratio of yields at two times is the inverse ratio of their comoving radiation entropies. Fig.~\ref{fig-band-yield} illustrates this dilution using the momentum-integrated populations of the two benchmarks.

A concrete example is the relic density if \(\chi\) is stable and becomes nonrelativistic. Let \(t_{\mathrm{th}}\) mark the establishment of a thermal radiation bath, with entropy density \(s_R(t_{\mathrm{th}})\). If the comoving \(\chi\) number is conserved between the out and thermalization times, its yield is \(Y_\chi=n_\chi^{\mathrm{out}}[a_{\mathrm{out}}/a(t_{\mathrm{th}})]^3/s_R(t_{\mathrm{th}})\). If comoving entropy is subsequently conserved, the present relic-density parameter is
\begin{equation}
 \Omega_\chi h^2
 =\frac{m_\chi s_0}{\rho_{c,0}/h^2}
 \frac{n_\chi^{\mathrm{out}}}{s_R(t_{\mathrm{th}})}
 \left[\frac{a_{\mathrm{out}}}{a(t_{\mathrm{th}})}\right]^3,
 \label{eq-relic-observable}
\end{equation}
where \(s_0\) and \(\rho_{c,0}\) are the present entropy and critical densities. The chain from the out spectrum to this constrained quantity consists of momentum integration, dilution of a conserved comoving number, and conversion to a yield after the radiation bath has thermalized. The out-number-to-relic conversion~\eqref{eq-relic-observable} applies to a stable, nonrelativistic relic under these assumptions. Gravitationally produced spectator dark-matter studies give concrete examples in which the relic abundance, and in some cases its isocurvature perturbations, are constrained cosmologically \cite{Markkanen:2015xuw,Ling:2021zlj}. The plotted single mode does not supply the full integral, the yield, or a numerical relic density.

The finite-band result has a direct conditional implication for a stable relic. Write $p_{\mathsf M}=a_{\mathsf M,\mathrm{end}}H_{\mathsf M,\mathrm{ref}}$ and $\mathcal D_{\mathsf M}=\Sigma_{R,\mathsf M}^{\mathrm{late}}/p_{\mathsf M}^3$. For an adiabatic out spectrum, define the positive dimensionless band contribution $\widehat{\mathscr N}_{\chi,\mathsf M}^{[1.25,12],\mathrm{out}}=(2\pi^2)^{-1}\int_{1.25}^{12}d\kappa\,\kappa^2n_{\mathsf M,k}^{\mathrm{out}}$. The late-yield relation~\eqref{eq-relic-from-yield} then implies
\begin{equation}
\begin{split}
     &\Omega_{\chi,\mathsf M}^{[1.25,12]}h^2
 =\frac{m_\chi s_0}{\rho_{c,0}/h^2}
 \frac{\widehat{\mathscr N}_{\chi,\mathsf M}^{[1.25,12],\mathrm{out}}}
 {\mathcal D_{\mathsf M}},\\&~~~~~~~~
 \Omega_{\chi,\mathsf M}^{\mathrm{total}}h^2\geq
 \Omega_{\chi,\mathsf M}^{[1.25,12]}h^2,
 \label{eq-finite-band-relic-bound}
\end{split}
\end{equation}
where the finite-band contribution is nonnegative and provides a lower bound on the total stable spectator abundance. The inequality follows from the nonnegative occupation outside the band. It applies after a stable adiabatic out projection and for conserved spectator number. The factor $p_{\mathsf M}^3$ is retained separately for each background. Requiring that the band alone not exceed the observed cold-dark-matter density, $\Omega_c h^2\simeq0.120$ \cite{Planck:2018vyg}, gives
\begin{equation}
 \mathcal D_{\mathsf M}\ge\mathcal D_{\mathsf M}^{\min},\quad
 \mathcal D_{\mathsf M}^{\min}
 =\frac{m_\chi s_0\,
 \widehat{\mathscr N}_{\chi,\mathsf M}^{[1.25,12],\mathrm{out}}}
 {(\rho_{c,0}/h^2)(\Omega_c h^2)} ,
 \label{eq-band-minimum-entropy}
\end{equation}
where the minimum entropy is the threshold at which the finite-band contribution reaches the observed cold-dark-matter density. If $\mathcal D_{\mathsf M}<\mathcal D_{\mathsf M}^{\min}$, this band alone overproduces dark matter. Values at or above the threshold pass this necessary test, with the total abundance still dependent on modes outside the band. The threshold refers to the combination of the selected production history and its late entropy.

For a specified post-thermalization entropy history, the finite-band contribution evolves as
\begin{equation}
\begin{split}
     &Y_{\chi,\mathsf M}^{[1.25,12]}(\Delta{\cal N})
 =\frac{\widehat{\mathscr N}_{\chi,\mathsf M}^{[1.25,12],\mathrm{out}}}
 {\mathcal D_{\mathsf M}(\Delta{\cal N})},\\&~~
 \mathcal D_{\mathsf M}(\Delta{\cal N})
 =\frac{\Sigma_{R,\mathsf M}(\Delta{\cal N})}{p_{\mathsf M}^3},
 \label{eq-finite-band-yield-evolution}
\end{split}
\end{equation}
where $\Delta{\cal N}$ counts e-folds from the specified thermalization time. This evolution separates the conserved produced comoving number from its dilution by radiation entropy. The late yield supplies the finite-band relic contribution in~\eqref{eq-finite-band-relic-bound}.

Fig.~\ref{fig-band-yield} applies the entropy-dependent finite-band yield~\eqref{eq-finite-band-yield-evolution} to the late finite-band populations with the stated entropy prescription. Both yields decrease because the chosen comoving radiation entropy grows from $10^{19}p_{\mathsf M}^3$ to $2\times10^{19}p_{\mathsf M}^3$. Their limiting yields are half of their values at $\Delta{\cal N}=0$. The spectator's comoving particle number is conserved throughout this example, so the decline is entropy dilution rather than a second episode of particle destruction. The $f(R,\phi)$ curve lies above the $F(R)$ curve because its computed dimensionless band number is larger under the same dimensionless entropy input. Since the two benchmarks have different $p_{\mathsf M}$, this comparison also specifies a different physical comoving entropy for each background. The graph is a finite-band yield under an assumed thermal history, rather than a dynamically calculated reheating temperature. Its late value enters the finite-band relic relation~\eqref{eq-finite-band-relic-bound} \cite{Markkanen:2015xuw,Ling:2021zlj}.

\begin{figure}[!t]
 \centering
\includegraphics[width=0.95\linewidth]{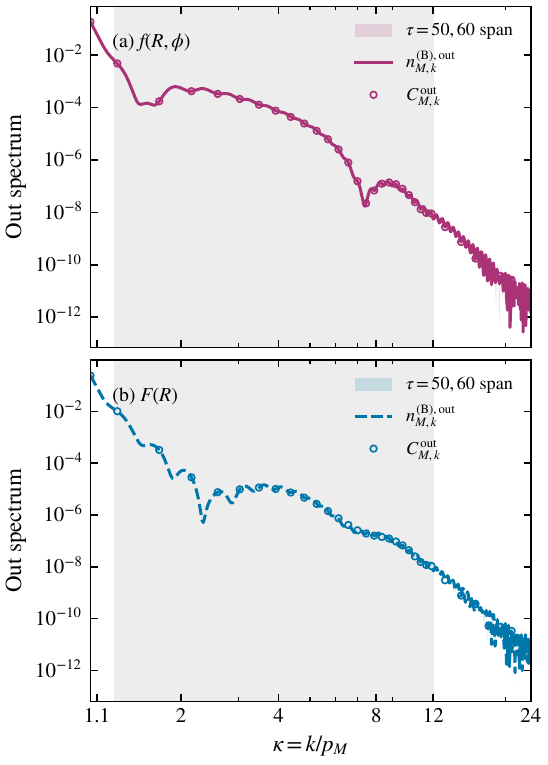}
 \caption{Momentum-resolved late spectra in the $f(R,\phi)$ benchmark in panel (a) and vacuum $F(R)$ in panel (b). Curves denote the Bogoliubov occupation $n_{\mathsf M,k}^{(B)}$ and open circles denote the independently obtained pair-number complexity $C_{\mathsf M,k}^{(S)}$. The plotted comparison uses projection times $\tau=50$ and 60, with the gray region marking the band $1.25\leq\kappa\leq12$. The horizontal coordinate is $\kappa=k/p_{\mathsf M}$ and each background has its own $p_{\mathsf M}$. Structure outside the shaded band is displayed as a spectral diagnostic and is not included in the reported finite-band abundance.}
 \label{fig-out-spectra}
\end{figure}

Fig.~\ref{fig-out-spectra} supplies the momentum-resolved late-time check. The Bogoliubov and Schr\"odinger routes start from the same vacuum and frequency history but are integrated separately. The spectra show a stronger response at relatively small $\kappa$ and a decreasing occupation toward larger $\kappa$. The dips and shoulders retain the phase information generated by successive nonadiabatic events and are not a thermal spectral shape \cite{Basso:2022tpd,Kolb:2023ydq}. The spectra at $\tau=50$ and $60$ overlap in the selected band. The corresponding band-integral drift and adiabaticity measures quantify the stability of this late spectrum. 

We define $B_{\mathsf M}(\tau)$ as the dimensionless band integral evaluated on each projection surface:
\begin{equation}
 \delta_{\rm out,\mathsf M}
 =\frac{|B_{\mathsf M}(60)-B_{\mathsf M}(50)|}{B_{\mathsf M}(60)},
 \label{eq-projection-drift}
\end{equation}
where $\delta_{\rm out,\mathsf M}$ measures the fractional change in the band integral between the two late projection surfaces.
The relative shift in $\mathcal D_{\mathsf M}^{\min}$ between these projections is exactly $\delta_{\rm out,\mathsf M}$ at fixed $m_\chi$. The adiabaticity values over $\tau\in[38,40]$ and the agreement of the spectra at $\tau=50$ and $60$ establish a stable late-time finite-band out spectrum for the benchmark histories.

\section{Two-mode squeezing and pair-number Krylov complexity}
\label{sec-complexity}

\subsection{From the Hamiltonian to the squeezed state}

This second route uses the same curvature-scalar and vacuum-curvature backgrounds summarized in Table~\ref{tab-actions}. The selected phenomenological history specifies \(a_{\mathsf M}\) and \(H_{\mathsf M}\), and hence the spectator frequency~\eqref{eq-common-frequency}. The spectator action~\eqref{eq-spectator-action} gives the canonical pair Hamiltonian~\eqref{eq-pair-hamiltonian}. We combine this Hamiltonian with a wave function of two-mode squeezed state and solve the Schr\"odinger equation. This construction is independent of the Bogoliubov integration used in Sec.~\ref{sec-particle}.

After the diagonal phase is removed in the adiabatic interaction picture, the pair-mixing Hamiltonian is
\begin{equation}
\begin{split}
 \hat H^{(I)}_{\mathsf{M},\mathbf k}=iq_{\mathsf{M},k}\Big[
 e^{2i\theta_{\mathsf{M},k}}\hat b_{\mathsf{M},\mathbf k}^{\dagger}
 \hat b_{\mathsf{M},-\mathbf k}^{\dagger}
 -e^{-2i\theta_{\mathsf{M},k}}\hat b_{\mathsf{M},\mathbf k}
 \hat b_{\mathsf{M},-\mathbf k}\Big],
 \label{eq-interaction-pair-hamiltonian}
\end{split}
\end{equation}
where \(q_{\mathsf{M},k}=\omega_{\mathsf{M},k}'/(2\omega_{\mathsf{M},k})\). The operators act on the spectator modes with momenta \(\mathbf k\) and \(-\mathbf k\). The modified-gravity sector enters through the background-dependent frequency. The squeezing refers to the spectator modes in the \(f(R,\phi)\) and vacuum \(F(R)\) backgrounds. The scalaron in vacuum \(F(R)\) is a background degree of freedom rather than the spectator field.

The two-mode state is expanded in the pair-number basis as
\begin{equation}
 |\Psi_{\mathsf{M},k}\rangle
 =\sqrt{1-|\zeta_{\mathsf{M},k}|^2}
 \sum_{j=0}^{\infty}\zeta_{\mathsf{M},k}^{\,j}
 |j_{\mathbf k},j_{-\mathbf k}\rangle,
 \quad |\zeta_{\mathsf{M},k}|<1.
 \label{eq-independent-squeezed-state}
\end{equation}
where $j$ labels the correlated pair-number states and $\zeta_{\mathsf M,k}$ determines their complex amplitudes. The prefactor normalizes the geometric distribution. Substituting the two-mode squeezed-state expansion~\eqref{eq-independent-squeezed-state} into the Schr\"odinger equation gives
\begin{equation}
 \zeta_{\mathsf{M},k}'
 =q_{\mathsf{M},k}\left[
 e^{2i\theta_{\mathsf{M},k}}
 -e^{-2i\theta_{\mathsf{M},k}}\zeta_{\mathsf{M},k}^2\right],
 \quad \zeta_{\mathsf{M},k}(\eta_{\mathsf{M},i})=0.
 \label{eq-zeta-general}
\end{equation}
where the first term generates squeezing from the vacuum and the quadratic term accounts for the subsequent coherent evolution of the squeezed state. We write
\begin{equation}
 \zeta_{\mathsf M,k}=e^{2i\varphi^{(S)}_{\mathsf M,k}}
 \tanh r^{(S)}_{\mathsf M,k},
 \label{eq-squeezing-parameterization}
\end{equation}
where \(r^{(S)}_{\mathsf M,k}\) and \(\varphi^{(S)}_{\mathsf M,k}\) are the squeezing strength and squeezing angle. Their evolution follows from
\begin{equation}
\begin{split}
 & {r^{(S)}_{\mathsf M,k}}'
=q_{\mathsf M,k}\cos\!\left[2\left(\theta_{\mathsf M,k}
 -\varphi^{(S)}_{\mathsf M,k}\right)\right],\\
 {\varphi^{(S)}_{\mathsf M,k}}'
 &=q_{\mathsf M,k}\coth\!\left(2r^{(S)}_{\mathsf M,k}\right)
 \sin\!\left[2\left(\theta_{\mathsf M,k}
 -\varphi^{(S)}_{\mathsf M,k}\right)\right],
\end{split}
\label{eq-squeezing-strength-angle}
\end{equation}
where the relative phase controls the sign of the squeezing-strength derivative. Its evolution therefore allows both squeezing and coherent de-squeezing during preheating.
At the vacuum point, the squeezing angle is determined by the regular limiting solution of \(\zeta_{\mathsf M,k}\). The angle controls the phase-sensitive evolution, while the complexity below depends on the squeezing strength.

In the common numerical coordinate, we use \(\bar q_{\mathsf{M},k}=\tfrac12d\ln\bar\omega_{\mathsf{M},k}/d\tau_{\mathsf{M}}\), \(d\theta_{\mathsf{M},k}/d\tau_{\mathsf{M}}=\bar\omega_{\mathsf{M},k}\), and \(\Gamma_{\mathsf{M}}=d{\cal N}_{\mathsf{M}}/d\tau_{\mathsf{M}}\). The squeezed-state evolution law~\eqref{eq-zeta-general} becomes
\begin{equation}
 \frac{d\zeta_{\mathsf{M},k}}{d{\cal N}_{\mathsf{M}}}
 =\frac{\bar q_{\mathsf{M},k}}{\Gamma_{\mathsf{M}}}
 \left[e^{2i\theta_{\mathsf{M},k}}
 -e^{-2i\theta_{\mathsf{M},k}}\zeta_{\mathsf{M},k}^2\right],
 \label{eq-zeta-common-coordinate}
\end{equation}
where $\Gamma_{\mathsf M}$ converts the dimensionless conformal-time derivative into the e-fold derivative used in the numerical comparison. The geometric pair-number distribution is \(P_{\mathsf{M},k}(j)=(1-|\zeta_{\mathsf{M},k}|^2)|\zeta_{\mathsf{M},k}|^{2j}\). The pair-number states form the Krylov chain. Its mean position defines
\begin{equation}
 C_{\mathsf{M},k}
 =\sum_{j=0}^{\infty}jP_{\mathsf{M},k}(j)
 =\frac{|\zeta_{\mathsf{M},k}|^2}{1-|\zeta_{\mathsf{M},k}|^2}
 =\sinh^2r^{(S)}_{\mathsf{M},k},
 \label{eq-complexity-pair-mean}
\end{equation}
where $j$ is the position on the pair-number Krylov chain and $P_{\mathsf M,k}(j)$ is its normalized probability. The mean position depends only on the squeezing strength. The regular complex equation for \(\zeta_{\mathsf M,k}\) is used at the initial vacuum because the polar equation for \(\varphi^{(S)}_{\mathsf M,k}\) contains a coordinate singularity at \(r^{(S)}_{\mathsf M,k}=0\). The squeezing strength and angle are reconstructed from \(r^{(S)}_{\mathsf M,k}=\operatorname{artanh}|\zeta_{\mathsf M,k}|\) and \(\varphi^{(S)}_{\mathsf M,k}=\tfrac12\arg\zeta_{\mathsf M,k}\). This procedure does not use \(\beta_{\mathsf M,k}\) as input.

\subsection{Squeezing strength and Krylov complexity}

The squeezing evolution~\eqref{eq-zeta-common-coordinate} and the pair-number mean~\eqref{eq-complexity-pair-mean} provide the basis for the numerical analysis. We integrate the squeezed-state equation independently across the complete history and display the results in the same three consecutive intervals. The regular variable \(\zeta_k\) is used at the vacuum point. The physical variables are reconstructed through \(r_k=\operatorname{artanh}|\zeta_k|\) and \(\varphi_k=\arg\zeta_k/2\). The same conformal-time solution is displayed against \({\cal N}_{\mathsf M}(\tau)\) in each panel.

\begin{figure*}[!t]
 \centering
 \includegraphics[width=0.98\textwidth]{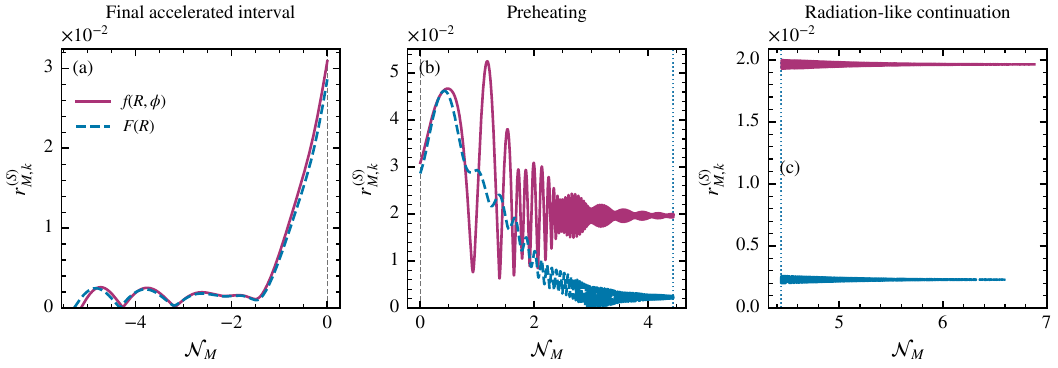}
 \caption{Squeezing strength from the independent two-mode Schr\"odinger route. Panels (a), (b), and (c) display the model-specific e-fold intervals~\eqref{eq-stage-efold-boundaries}. They cover final acceleration, oscillatory preheating, and the radiation-like continuation. Each background has its own mapped boundaries. ${\cal N}=0$ is outside panel (c).}
 \label{fig-r-three-stages}
\end{figure*}

Fig.~\ref{fig-r-three-stages} presents the squeezing strength obtained from the independent two-mode Schr\"odinger evolution. In panel (a), the time-dependent quadratic Hamiltonian couples the spectator modes with momenta $k$ and $-k$. The state evolves away from the initial unsqueezed vacuum, leading to a gradual increase in $r_{\mathsf M,k}^{(S)}$ with small phase-dependent variations. The squeezing angle determines the growth and coherent evolution through the coupled squeezing equations~\eqref{eq-squeezing-strength-angle}. This behavior reflects pairwise squeezing induced by the time-dependent background, consistent with the established squeezed-state description of cosmological perturbations \cite{Grishchuk:1990bj,Polarski:1995jg,Li:2023ekd,Li:2024kfm,Li:2026jxx}. During preheating, background oscillations modulate the mixing rate and the relative phase $\theta_{\mathsf M,k}-\varphi_{\mathsf M,k}^{(S)}$. Consequently, the squeezing strength alternates between growth and coherent de-squeezing. The larger excursions in the $f(R,\phi)$ curve reflect the more persistent modulation in this benchmark. In panel (c), the prescribed oscillatory modulation gradually decays. As the effective frequency approaches adiabatic evolution, $|q_{\mathsf M,k}|$ becomes small relative to $\omega_{\mathsf M,k}$, and the squeezing strength approaches a finite plateau. This late-time value retains the accumulated effect of earlier mode mixing rather than arising from thermal relaxation. The resulting evolution is consistent with the weakening of coherent squeezing dynamics in the prescribed radiation-like background. Thermal and open-system studies exhibit different late-time behaviors because they involve distinct state and evolution prescriptions \cite{Li:2024iji,Li:2024ljz,Zhai:2024odw}. The three stages therefore reveal how the background modulation and squeezing angle govern the growth, oscillations, and late-time stabilization of the squeezing strength.

\begin{figure*}[!t]
 \centering
 \includegraphics[width=0.98\textwidth]{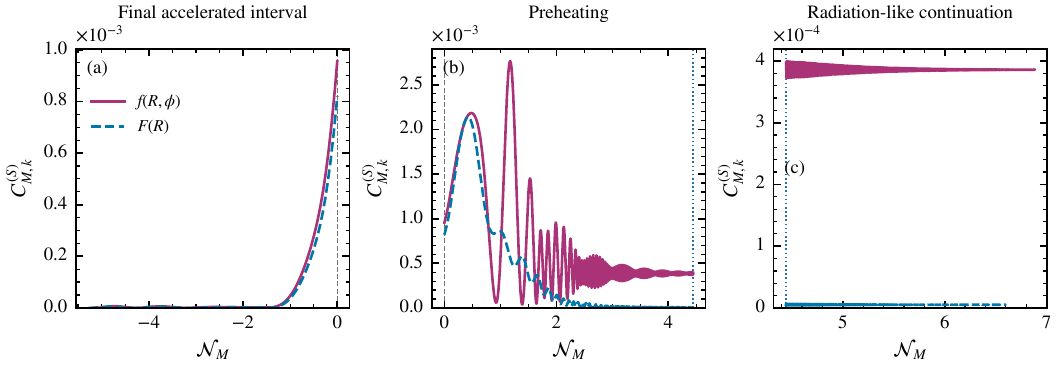}
 \caption{Pair-number Krylov complexity from the independently evolved squeezed state. The panels use the three consecutive model-dependent e-fold intervals listed in~\eqref{eq-stage-efold-boundaries}. The last panel begins at ${\cal N}_{\mathrm{FR}}=4.440$ and ${\cal N}_{\mathrm{FRP}}=4.444$, not at the inflationary exit.}
 \label{fig-C-three-stages}
\end{figure*}

Fig.~\ref{fig-C-three-stages} shows the pair-number Krylov complexity, defined as the mean position of the squeezed state on the pair-number Krylov chain through Eq.~\eqref{eq-complexity-pair-mean}. In panel (a), the time-dependent Hamiltonian drives the state away from the vacuum site and increases the mean pair number. During preheating, the oscillating mixing rate and squeezing angle produce alternating growth and coherent de-squeezing. This phase-sensitive behavior follows from
$C_{\mathsf M,k}'=q_{\mathsf M,k}\sinh(2r^{(S)}_{\mathsf M,k})\cos[2(\theta_{\mathsf M,k}-\varphi^{(S)}_{\mathsf M,k})]$. In panel (c), the weakened modulation suppresses further changes, leaving a nearly constant complexity that records the pair-production history. The larger excursions and late value in the $f(R,\phi)$ benchmark follow from its prescribed background parameters. These features are consistent with the phase-dependent squeezing and Krylov evolution discussed in earlier cosmological studies \cite{Li:2024kfm,Li:2024ljz,Zhai:2024odw,Li:2026cry}.

\subsection{Comparison of the two routes and physical interpretation}
\label{sec-route-comparison}

The particle-production and Krylov complexity calculations have now been completed separately. We compare their stage-resolved evolution on the same prescribed background and e-folding coordinate. They use the same initial vacuum and effective frequency, but neither numerical result is defined by substituting the other into its evolution equation.

\begin{figure*}[!t]
 \centering
 \includegraphics[width=0.98\textwidth]{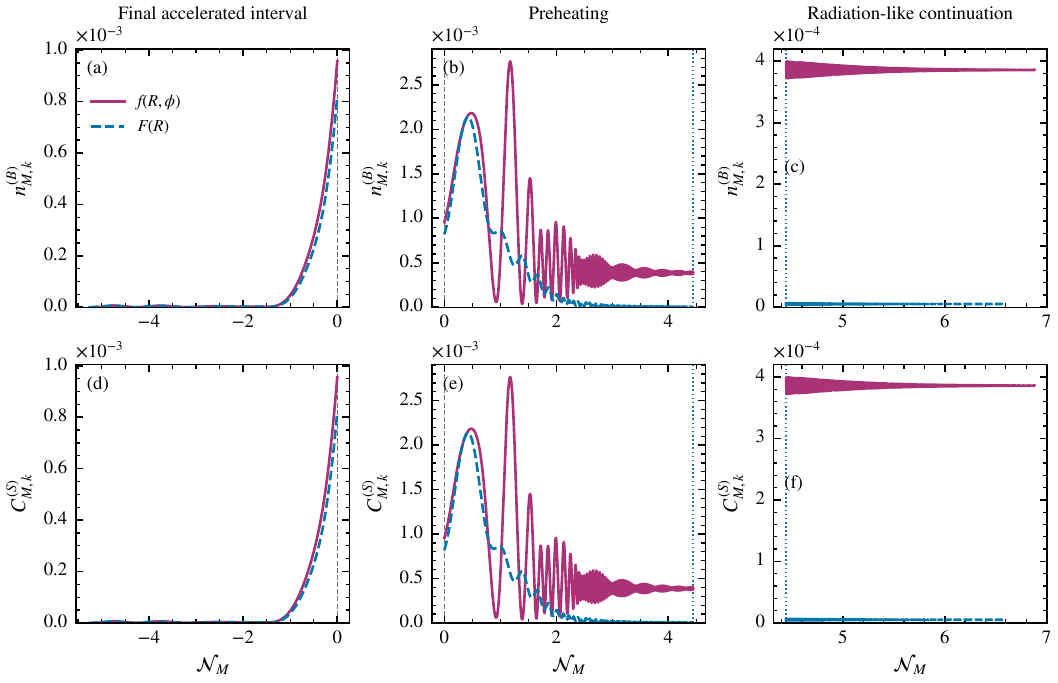}
 \caption{Bogoliubov occupation (upper) and pair-number Krylov complexity (lower), plotted separately on the three model-specific e-fold intervals~\eqref{eq-stage-efold-boundaries}. Both solutions continue across the boundaries $\tau=0$ and $12$. In the third column the common exit coordinate ${\cal N}=0$ is outside the plotted range.}
 \label{fig-nC-three-stages}
\end{figure*}

\begin{figure*}[!t]
 \centering
 \includegraphics[width=0.98\textwidth]{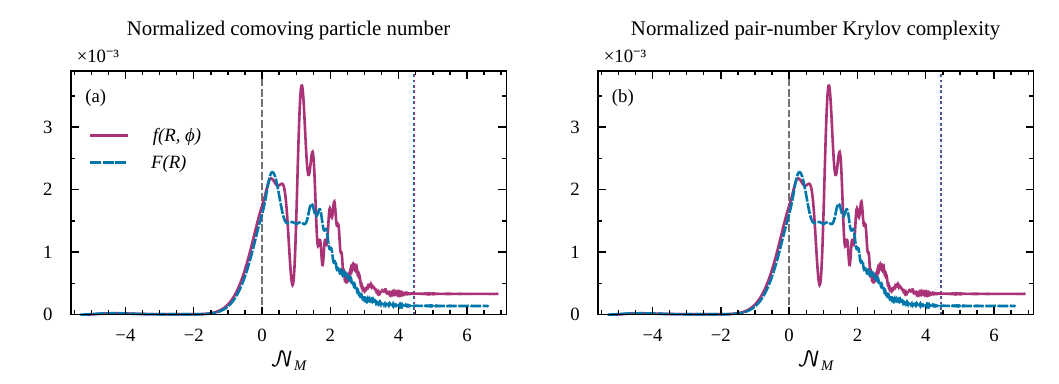}
 \caption{Finite-band comparison of the Bogoliubov comoving particle number in panel (a) and the independently integrated pair-number Krylov complexity in panel (b). Magenta denotes the prescribed $f(R,\phi)$ history and blue denotes the vacuum $F(R)$ reference. Each background uses $1.25\leq\kappa\leq12$ and its own e-fold coordinate ${\cal N}_{\mathsf M}$. Both vertical quantities are normalized by $(a_{\mathsf M,\mathrm{end}}H_{\mathsf M,\mathrm{ref}})^3$. The dashed line marks the inflationary exit and the dotted line marks the end of the prescribed oscillatory interval.}
 \label{fig-finite-band-comparison}
\end{figure*}

Fig.~\ref{fig-nC-three-stages} places the two independently evolved quantities side by side. The upper row shows Bogoliubov occupation and the lower row shows pair-number Krylov complexity. Both grow near the inflationary exit, oscillate during preheating, and settle during the radiation-like continuation. The preheating oscillations follow from phase-sensitive interference between successive nonadiabatic mixing events. In the squeezed-state description, the declining portions are coherent de-squeezing. The larger response in the prescribed $f(R,\phi)$ history is a feature of the selected benchmark parameters. The finite-band integrals provide the corresponding momentum-integrated comparison in Fig.~\ref{fig-finite-band-comparison}.

Only at this comparison stage do we invoke the formal relation between occupation and squeezing. For the same exact vacuum Gaussian solution, and with the phase convention used here, the two parametrizations obey
\begin{equation}
 \zeta_{\mathsf M,k}=\frac{\beta_{\mathsf M,k}^{*}}{\alpha_{\mathsf M,k}^{*}},
 \quad |\alpha_{\mathsf M,k}|^2-|\beta_{\mathsf M,k}|^2=1,
 \label{eq-zeta-bogoliubov-map}
\end{equation}
where the ratio of Bogoliubov amplitudes parametrizes the same normalized Gaussian state in the common oscillator convention. It follows under these assumptions that
\begin{equation}
 C_{\mathsf M,k}=\sinh^2r^{(S)}_{\mathsf M,k}
 =|\beta_{\mathsf M,k}|^2=n^{(B)}_{\mathsf M,k}.
 \label{eq-n-C-identity}
\end{equation}
This identity relates two representations of one state. It is not an input to either independent integration. Agreement is meaningful only when both calculations use the same vacuum, oscillator frequency, time coordinate, phase convention, and pair-number basis. An out-particle interpretation further requires an adiabatic, stable final spectrum.

To extend the comparison beyond the selected mode, we integrate the independently obtained complexity spectrum over the same dimensionless momentum interval as Fig.~\ref{fig-comoving-number}. The normalized finite-band quantity is
\begin{equation}
\begin{split}
     \widehat{\mathscr C}_{\mathsf M}&^{[1.25,12]}({\cal N}_{\mathsf M})
 =\frac{\mathscr C_{\mathsf M}^{[1.25,12]}}
 {(a_{\mathsf M,\mathrm{end}}H_{\mathsf M,\mathrm{ref}})^3}
\\& =\frac{1}{2\pi^2}\int_{1.25}^{12}d\kappa\,\kappa^2
 C_{\mathsf M,k}({\cal N}_{\mathsf M}),
 \quad k=a_{\mathsf M,\mathrm{end}}H_{\mathsf M,\mathrm{ref}}\kappa.
 \label{eq-finite-band-complexity}
\end{split}
\end{equation}
where the momentum weight and integration limits coincide with those of the independently computed occupation integral. The squeezed-state equation is solved separately for each momentum in the integration band. Its initial vacuum, effective frequency, and evaluation time match those used for the Bogoliubov spectrum. The independent complexity integral~\eqref{eq-finite-band-complexity} does not use the Bogoliubov coefficients as input. Both dimensionless integrals use the same $\kappa^2$ weight and the same model-dependent e-fold coordinate. Their comparison concerns a finite momentum band. A complete physical density requires the full momentum range and the corresponding model-dependent factor $(a_{\mathsf M,\mathrm{end}}H_{\mathsf M,\mathrm{ref}})^3$.

Fig.~\ref{fig-finite-band-comparison} compares the independently calculated finite-band Bogoliubov particle number and pair-number Krylov complexity. Both quantities exhibit the same growth near the inflationary exit, phase-dependent oscillations during preheating, and late-time plateaus. The maximum absolute differences between the two routes are $1.69\times10^{-14}$ for the $f(R,\phi)$ history and $1.71\times10^{-15}$ for the $F(R)$ history. Over $\tau\in[38,40]$ and $1.25\leq\kappa\leq12$, the maximum adiabaticity parameters are $2.50\times10^{-5}$ and $3.50\times10^{-5}$, respectively. The peak-to-peak changes in the finite-band integrals over this interval are approximately $0.019\%$ and $0.065\%$. Together with the overlapping momentum spectra at $\tau=50$ and $60$, these results establish stable late-time finite-band out spectra and the numerical agreement of the two independent routes. The finite band gives a positive contribution to the full comoving particle number. Since $p_{\mathsf M}$ differs between the two histories, the common dimensionless interval corresponds to different comoving momentum intervals $[1.25p_{\mathsf M},12p_{\mathsf M}]$.

For a stable, nonrelativistic spectator with conserved comoving number, the full complexity spectrum gives the relic-density functional
\begin{equation}
 \Omega_{\chi,\mathsf M}^{(C)}h^2
 =\frac{m_\chi s_0}{2\pi^2(\rho_{c,0}/h^2)\Sigma_{R,\mathsf M}^{\mathrm{late}}}
 \int_0^\infty dk\,k^2 C_{\mathsf M,k}^{\mathrm{out}},
 \label{eq-complexity-relic-map}
\end{equation}
where the momentum-integrated out complexity supplies the conserved comoving population entering the relic-density functional under the same-state conditions. For the same vacuum Gaussian state and oscillator basis, the occupation-complexity identity~\eqref{eq-n-C-identity} identifies this integral with the Bogoliubov comoving particle number. Within the finite band, the independent agreement in Fig.~\ref{fig-finite-band-comparison} similarly maps $\widehat{\mathscr C}_{\mathsf M}^{[1.25,12],\mathrm{out}}$ to the nonnegative finite-band relic contribution~\eqref{eq-finite-band-relic-bound}. A specified $\mathcal D_{\mathsf M}$ turns that contribution into a conditional lower bound on the stable relic density. The measured dark-matter abundance then supplies a definite cosmological constraint on this particular pair-number complexity construction.

\begin{figure}[!t]
 \centering
 \includegraphics[width=0.48\textwidth]{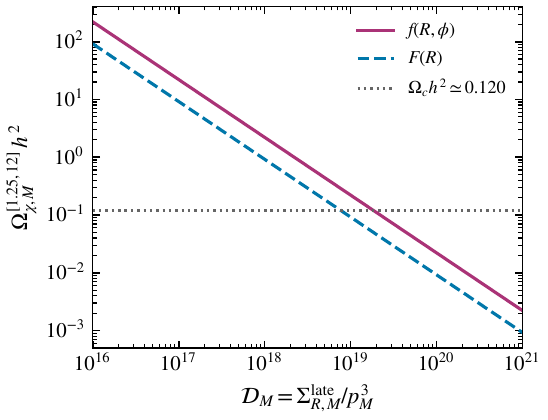}
 \caption{Finite-band contribution to the present-day stable spectator relic-density parameter as a function of the dimensionless late comoving entropy $\mathcal D_{\mathsf M}=\Sigma_{R,\mathsf M}^{\rm late}/p_{\mathsf M}^3$. The magenta $f(R,\phi)$ curve and dashed blue $F(R)$ curve use their respective late band occupation integrals and $m_\chi=10^{-5}M_{\mathrm{Pl}}$. The dotted horizontal line marks the observed cold-dark-matter density $\Omega_c h^2\simeq0.120$ \cite{Planck:2018vyg}. Each curve is a positive contribution from $1.25\leq\kappa\leq12$, not the full relic abundance. The entropy parameter is varied as an external input rather than computed from the prescribed radiation-like scale factor.}
 \label{fig-relic-constraint}
\end{figure}

Fig.~\ref{fig-relic-constraint} displays the inverse-entropy dependence of the finite-band relic contribution~\eqref{eq-finite-band-relic-bound}. Its intersections with the observed-density line are graphical estimates of the minimum-entropy condition~\eqref{eq-band-minimum-entropy}. As an approximate cross-check, the zero-e-fold intercepts of Fig.~\ref{fig-band-yield} give $B_{\rm FRP}\sim3.3\times10^{-4}$ and $B_{\rm FR}\sim1.4\times10^{-4}$ when multiplied by the stated input $\mathcal D_{\mathsf M}(0)=10^{19}$. Using $m_\chi=10^{-5}M_{\rm Pl}$ with the reduced Planck mass and $s_0/(\rho_{c,0}/h^2)\simeq2.74\times10^8\,\mathrm{GeV}^{-1}$ yields indicative thresholds of $\mathcal D_{\rm FRP}^{\min}\sim1.8\times10^{18}$ and $\mathcal D_{\rm FR}^{\min}\sim8\times10^{17}$. These estimates use plot-level precision. Their ordering refers to the two prescribed histories on their respective dimensionless bands and under the same dimensionless entropy input. A bound on a specific thermal history requires the physical normalization of its entropy.

The stable-relic relation can therefore be written directly in terms of the out-state Krylov spectrum. Defining $\mathscr C_{\mathsf M}^{\rm out}=(2\pi^2)^{-1}\int_0^\infty dk\,k^2 C_{\mathsf M,k}^{\rm out}$, the same-state identity gives $\mathscr C_{\mathsf M}^{\rm out}=\mathscr N_{\chi,\mathsf M}^{\rm out}$. The conserved comoving-number law then becomes $d\mathscr C_{\mathsf M}^{\rm out}/d{\cal N}_{\mathsf M}=0$, and the yield is $Y_{\chi,\mathsf M}=\mathscr C_{\mathsf M}^{\rm out}/\Sigma_{R,\mathsf M}$. Thus the momentum-integrated out complexity enters the relic-abundance calculation through the specified radiation entropy.

\subsection{Out-mode counting observables}
\label{sec-counting-observables}

The out basis gives an operational interpretation of the pair-number Krylov mean. Consider a finite comoving volume and a nonzero mode pair $(\mathbf k,-\mathbf k)$ after both the occupation and the adiabatic projection have stabilized. In this paragraph the background label is suppressed. Let $\hat b_{\mathbf k}^{\rm out}$ annihilate the chosen positive-frequency out mode and define
\begin{equation}
 \hat N_{\mathbf k}^{\rm out}
 =\hat b_{\mathbf k}^{{\rm out}\dagger}\hat b_{\mathbf k}^{\rm out},
 \qquad
 \hat J_k=\frac{\hat N_{\mathbf k}^{\rm out}
                    +\hat N_{-\mathbf k}^{\rm out}}{2} ,
 \label{eq-out-count-operator}
\end{equation}
where $\hat N_{\mathbf k}^{\rm out}$ counts particles in one out mode and $\hat J_k$ counts correlated pairs on the pair-number sector.
On the pair-number states, $\hat J_k|j_{\mathbf k},j_{-\mathbf k}\rangle
=j|j_{\mathbf k},j_{-\mathbf k}\rangle$. Thus a number measurement that resolves the two out modes directly samples the Krylov-site probabilities. Its mean gives
\begin{equation}
 \langle\hat J_k\rangle=C_k^{\rm out} =\langle\hat N_{\mathbf k}^{\rm out}\rangle
 =|\beta_k^{\rm out}|^2 ,
 \label{eq-out-count-complexity}
\end{equation}
where the expectation value is taken in the evolved vacuum Gaussian state in the adiabatic out basis.
Each pair is counted once by $\hat J_k$. Integrating individual occupations over all momenta counts particles, with both members of each pair included. This fixes the counting convention in the abundance calculation. During nonadiabatic evolution the instantaneous oscillator basis gives a diagnostic for the calculation; a particle-count interpretation uses the specified adiabatic out projection.

The two detectors can also measure the connected coincidence statistic $\mathcal V_k=\operatorname{Cov}(N_{\mathbf k}^{\rm out},
N_{-\mathbf k}^{\rm out})$. The quadratic production process generates the geometric pair-number distribution underlying the complexity definition~\eqref{eq-complexity-pair-mean}. Its variance therefore gives
\begin{align}
 \mathcal V_k = C_k^{\rm out}(1+C_k^{\rm out}),~~~~
 C_k^{\rm out}=\frac{\sqrt{1+4\mathcal V_k}-1}{2}.
 \label{eq-count-covariance}
\end{align}
The mean pair count and the opposite-momentum covariance therefore provide complementary statistical characterizations of the same pair-number Krylov complexity. The covariance distinguishes the correlated pair state from independently populated modes with the same marginal occupations. Number correlations characterize the pair population, while phase-sensitive observables characterize the squeezing phase. 

For an idealized realization with independent detection efficiencies $\varepsilon_+$ and $\varepsilon_-$, the registered counts $D_\pm$ satisfy $\langle D_\pm\rangle=\varepsilon_\pm C_k^{\rm out}$ in the absence of a mean background. Conditional binomial detection in the two arms gives
\begin{equation}
 \operatorname{Cov}(D_+,D_-)
 =\varepsilon_+\varepsilon_-\,C_k^{\rm out}(1+C_k^{\rm out}),
 \label{eq-detected-covariance}
\end{equation}
where the efficiency product accounts for independent losses in the two counting channels. Backgrounds independent of the signal and of one another leave the cross covariance unchanged, while correlated backgrounds or cross talk must be calibrated. The equality can be tested by comparing the efficiency-corrected mean and covariance in matched out modes of a two-mode parametric simulator. The cosmological application considered here uses the out-mode count spectrum~\eqref{eq-out-count-complexity} as input to the abundance bounds in Sec.~\ref{sec-particle-effects}; the coincidence protocol specifies a laboratory readout of the same pair-number statistic.

\section{Conclusion and outlook}
\label{sec-conclusion}

We have studied gravitational particle production and pair-number Krylov complexity for a stable massive spectator field during inflation, oscillatory preheating, and a subsequent radiation-like expansion. The two expansion histories are prescribed phenomenological benchmarks motivated by curvature-scalar $f(R,\phi)$ gravity and vacuum $F(R)$ gravity. They provide two distinct frequency histories for the independent quantum evolutions considered here.

Starting from the same adiabatic in vacuum, we independently evolved the Bogoliubov coefficients and the two-mode Schr\"odinger state. The mode occupation and pair-number Krylov complexity both grow near the inflationary exit, undergo phase-dependent oscillations during preheating, and approach late-time plateaus in the radiation-like regime. The preheating oscillations arise from interference between successive nonadiabatic mixing events. In the squeezed-state description, the declining portions correspond to coherent de-squeezing. The two independently calculated finite-band integrals over $1.25\leq\kappa\leq12$ agree, with maximum absolute differences of $1.69\times10^{-14}$ and $1.71\times10^{-15}$ in the two benchmark histories. The maximum adiabaticity parameters over $\tau\in[38,40]$ are $2.50\times10^{-5}$ and $3.50\times10^{-5}$, while the peak-to-peak changes of the finite-band integrals are approximately $0.019\%$ and $0.065\%$. The momentum-resolved spectra at $\tau=50$ and $60$ also overlap in the selected band. These results establish the stability of the late finite-band out spectra and the numerical agreement of the independent Bogoliubov and Schr\"odinger calculations. For the same vacuum Gaussian state and oscillator basis, the identity $C_{\mathsf M,k}=n^{(B)}_{\mathsf M,k}$ explains this agreement.

For a stable spectator with conserved comoving number, the out spectrum determines the comoving particle population. A specified comoving radiation entropy converts this population into a yield and a relic-abundance contribution. The integral over $1.25\leq\kappa\leq12$ gives a positive finite-band contribution. Comparing it with the observed cold-dark-matter density yields a lower bound on the late comoving radiation entropy for each prescribed production history. The same-state identity maps the independently calculated finite-band pair-number Krylov complexity to this relic-abundance contribution. We therefore establish a quantitative connection between finite-band pair-number Krylov complexity and a contribution to the dark-matter relic abundance, providing a cosmological application of Krylov complexity to gravitational particle production.

Finally, in the two-mode out basis, the mean correlated pair count equals the pair-number Krylov complexity, and the connected opposite-momentum number covariance is $C_k^{\rm out}(1+C_k^{\rm out})$ for the geometric pair distribution. These relations connect the mean pair population and its opposite-momentum correlations to the same Krylov complexity. Together with the relic-abundance calculation, they give complementary statistical and cosmological characterizations of the out-state pair-number complexity.

\subsection*{Acknowledgments}

This work was supported by the National Natural Science Foundation of China (Grant Nos. 12665017, 12665009, and 12265010), the Guizhou Provincial Natural Science Foundation (Grant No. 2025YJSKYJJ178), the Natural Science Foundation of Guizhou Minzu University (Grant No. GZMUBS7), the Hunan Provincial Department of Education (Grant No. 25B0480), and the Guizhou Provincial Department of Science and Technology (Grant Nos. MS[2025]219 and CXTD[2025]030).

\bibliography{refs.bib}

\end{document}